\documentclass[aps,pra,10pt,twocolumn,superscriptaddress,longbibliography,nofootinbib,floatfix]{revtex4-2}

\usepackage{amsmath,amssymb,bm,mathtools}
\usepackage{graphicx}
\usepackage{booktabs}
\usepackage{braket}
\usepackage{microtype}
\usepackage{xcolor}
\usepackage[colorlinks=true,citecolor=blue!55!black,linkcolor=blue!55!black,urlcolor=blue!55!black]{hyperref}
\hypersetup{
  pdftitle={Energy-dependent vibrational frame transformation for a Jahn--Teller triatomic system: electron-H3+ collisions},
  pdfauthor={Riyad Hassaine and Chris H. Greene}
}

\graphicspath{{figures/}}
\newcommand{\dd}{\mathrm{d}}
\newcommand{\cmn}{\mathrm{cm}^{-1}}
\newcommand{\Ha}{E_{\mathrm{h}}}
\newcommand{\abohr}{a_0}

\newcommand{\Tr}{\operatorname{Tr}}
\newcommand{\cond}{\operatorname{cond}}
\newif\ifshowchris
\showchrisfalse

\begin{document}

\title{Energy-dependent vibrational frame transformation for a Jahn--Teller triatomic system: electron-\texorpdfstring{$\mathrm{H}_3^+$}{H3+} collisions}
\author{Riyad Hassaine}
\author{Chris H. Greene}
\affiliation{Department of Physics and Astronomy, Purdue University, West Lafayette, Indiana 47907, USA}

\date{\today}

\begin{abstract}
Vibrational frame transformation theory provides a way to take fixed-nuclei 
scattering information for an electron collision with a positively charged molecular ion and transform it into a physical scattering matrix with quantized ionic vibrational indices. The conventional energy-independent
frame transformation (EIFT) can become inaccurate when the body-frame quantum defect or reaction matrix varies strongly with energy. An energy-dependent frame transformation (EDFT) 
has improved the description of electron scattering from diatomic ions.  Here we address electron-impact vibrational excitation in a 
model of low-energy $e-\mathrm{H}_3^+$ collisions that incorporates the doubly degenerate bending vibration and the Jahn--Teller-coupled $p\Pi$ doublet. A direct, essentially exact calculation for the same
finite model (DIRECT) provides a controlled reference. With symmetrized reaction matrices and an EIFT reference energy of
$0.010\,\Ha$, EDFT gives smaller integrated-probability errors
and smaller median resonance displacements from DIRECT than EIFT
does for all three bending transitions. Below threshold, at the same
EIFT reference energy and $Q_{\max}=21$, EDFT gives smaller deviations
from DIRECT for nine of the ten bound levels paired with both methods,
with each deviation measured in the effective quantum number of the
dominant DIRECT channel. This benchmark extends direct tests of EDFT from diatomic
models to a triatomic system with Jahn--Teller coupling.
\end{abstract}
\maketitle

\section{Introduction}
\label{sec:introduction}

A number of recent successes have demonstrated improvement in the quantitative accuracy of the vibrational frame transformation theory description of electron collisions with a diatomic molecular ion \cite{Hvizdos2020,Hvizdos2025,Hvizdos2026}. The primary motivation for those studies, which also utilize multichannel quantum defect theory (MQDT), has been to achieve a high accuracy approximation that quantitatively computes the processes of vibrational excitation and dissociative recombination at low electron collision energies. To date the EDFT has not been extended to the rich world of triatomic targets where the body frame scattering information or quantum defect function $\mu(\mathcal E,R)$ depends on more than one vibrational coordinate.  The present study explores this desirable extension of the theory, and benchmarks its accuracy by treating a model that can be solved to high accuracy directly, similar in spirit to Ref.~\cite{Hvizdos2025}.  For this benchmarking test, we have designed a model that resembles rather closely the Jahn--Teller system of a $p$-wave electron that collides with H$_3^+$ in its ground vibrational state.

The triatomic hydrogen ion is a central species in molecular spectroscopy and interstellar chemistry.  Its infrared spectrum was first observed in the laboratory by Oka \cite{Oka1980}, and its subsequent detection in dense and diffuse clouds established $\mathrm{H}_3^+$ as both a driver of ion--molecule chemistry and a probe of cosmic-ray ionization and cloud path length \cite{GeballeOka1996,McCall1998,Oka2013}.  In dense clouds, $\mathrm{H}_3^+$ is formed almost entirely from its precursor $\mathrm{H}_2^+$ by a fast ion--molecule reaction with $\mathrm{H}_2$, so that electron-impact processes competing with this formation channel, including rovibrational excitation and dissociative recombination of $\mathrm{H}_2^+$ itself, remain of direct astrochemical relevance \cite{Hassaine2025b}. 

Electron collisions can redistribute the internal populations of $\mathrm{H}_3^+$ through rovibrational excitation and, in some cases, destroy the ion through dissociative recombination. Their theoretical description is demanding because a low-energy collision simultaneously samples an electronic continuum, bound and autoionizing Rydberg series converging to multiple ionic thresholds, and nuclear motion in a molecule with a doubly-degenerate vibrational coordinate.  In fact, the full Rydberg manifold probed by vibrational excitation or dissociative recombination exhibits an infinite number of conical intersections, adding to the difficulties for theory when approached within the usual Born-Oppenheimer framework~\cite{kokoouline2004triatomic}.

For $\mathrm{H}_3^+$, the dominant low-energy short-range mechanism is the Jahn--Teller coupling between the in-plane electronic $p$ doublet and the degenerate bending vibration. Here ``bending'' denotes the doubly degenerate vibrational mode,
with normal-coordinate amplitude $\rho$, polar angle $\phi$,
and vibrational angular-momentum quantum number $m=\ell_2$.  Kokoouline {\it et al.} \cite{KokooulineNature2001,KokooulineGreene2003} showed that Jahn--Teller coupling can account for the surprisingly large low-energy dissociative recombination rate of $\mathrm{H}_3^+$.  A subsequent three-dimensional multichannel-quantum-defect-theory (MQDT) treatment incorporated $D_{3h}$ symmetry, vibration, rotation, permutation symmetry, nuclear-spin restrictions, autoionization, and predissociation in a unified framework \cite{KokooulineGreene2003}.  State-resolved excitation calculations then established the low-lying near-threshold collision physics and the rovibrational channels \cite{Kokoouline2010} involved. The short-range electronic structure underlying these treatments derived from quantum chemical computations of the fixed-nuclei H$_3$ Rydberg states, which provide geometry-dependent effective-quantum-number and quantum-defect surfaces \cite{NagerJungen1982,StaibDomcke1990,Mistrik2000}.

A vibrational frame transformation connects the body-frame electron-ion scattering information to a rovibrational collision matrix whose indices are the asymptotic ionic channels.  In the reaction region (small $r$), the electron is described most naturally by its body-frame electronic symmetry and by the fixed nuclear geometry $\vec{R}$; outside that region (large $r$), the relevant channel labels are quantized ionic vibrational states.  Molecular MQDT projects the short-range phase information onto the
large-$r$ representation~\cite{Jungen1996}. Early MQDT studies of
$\mathrm{H}_2$ and $\mathrm{D}_2$ used the frame transformation to
relate short-range quantum defects to rovibronic photoabsorption
spectra~\cite{JungenAtabek1977}.

The original formulation of the energy-independent frame transformation (EIFT) prescription extracts the quantum defect function along a particular Born--Oppenheimer potential energy
curve~\cite{atabek1976quantum,Jungen_Dill_JCP_1980}. Another variant of the EIFT
evaluates the fixed-nuclei phase at a single body-frame electron
energy $\mathcal E_{\mathrm{ref}}$ and then performs the nuclear
projection. This approximation is most reliable when the phase varies little over the electron energies sampled by the relevant ionic channels.

The energy-dependent vibrational frame transformation (EDFT) retains the body-frame electron energy as a channel-dependent quantity, when performing the transformation. Some early attempts to incorporate this energy dependence had limited success but are no longer being pursued, as in Refs.~\cite{GreeneJungen1985,GaoGreene1989}. This is because the right-channel prescription of Ref.~\cite{GaoGreene1990} has proven to be highly successful in test applications, see Refs.~\cite{Hvizdos2025,Hvizdos2026}.  In this method, each column of the frame-transformed sine $S$ and cosine $C$ matrices is evaluated at the electron channel energy associated with the collision channel of that column,
\begin{equation}
 \mathcal E_b(E)=E-E_b^+,
 \label{eq:right-channel-energy}
\end{equation}
where $E$ is the total energy measured from the ionic ground threshold and $E_b^+$ is the threshold of the ionic ket channel.  See, for instance, Eq.~(11) of Ref.~\cite{Hvizdos2025}. Recent tests based on finite-range diatomic models have shown that this strategy can accurately determine laboratory-frame scattering matrices including complex multichannel resonances, in benchmark studies of the competing ionization and dissociation channels of the {\it gerade} symmetry of $\mathrm{H}_2$ \cite{Hvizdos2025} and also for the {\it ungerade} symmetry \cite{Hvizdos2026}. These diatomic benchmarks involve a single vibrational
coordinate. The present model includes both components of the degenerate bending mode. The EDFT is nevertheless an approximate theory: the key approximations include a finite reaction volume, finite electronic and nuclear channel truncations, interpolation that is normally required for the body-frame surfaces, and the right-channel prescription in the actual frame transformation integrals.  A direct calculation built from the same model electron-ion interaction and channel truncation is therefore required as a controlled reference when extending the method to new systems, such as the triatomic target ion considered here.

This benchmark extends those tests to electron-impact vibrational excitation
in a triatomic model of $\mathrm{H}_3^+$ in which the doubly degenerate bending
mode couples to the in-plane electronic $p\Pi$ doublet.
The two electronic branches in the Born-Oppenheimer approximation meet at a conical intersection at the equilateral geometry and split as the nuclei bend.

The circular symmetry of the model gives rise to a conserved
pseudorotation quantum number~\cite{LonguetHiggins1958,FosterJonas2017}.
In our convention it is $J_2/2=m-\Lambda/2$, where $m$ is the
bending angular-momentum quantum number and $\Lambda=\pm1$
is the body-fixed projection of the electronic orbital angular
momentum. The $2\pi$ periodicity of the bending functions requires
integer $m$, so $J_2/2$ takes half-odd-integer values.
For an ion in its vibrational ground state, the two incident
$p\Pi$ components belong to equivalent blocks with $J_2=\pm1$,
as shown in Sec.~\ref{sec:J2-blocks}. This symmetry lets us compare
DIRECT, EDFT, and EIFT in a single block while retaining the
Jahn--Teller coupling responsible for the conical intersection.

The body-frame energy-dependent scattering amplitude is generated
by carrying out an $R$-matrix calculation within a finite box radius.
The vibrational basis is that of a two-dimensional harmonic oscillator
for the doubly degenerate mode.

The three calculations carried out all use the same ionic thresholds, retained channel sets, nuclear quadratures, Coulomb Whittaker reference functions and matching conventions, and MQDT closed-channel elimination.  In the $p\Pi$ sector, DIRECT solves the coupled electronic radial--bending problem within the retained basis and constructs the essentially exact (within the truncated channel set) laboratory-frame $R$ matrix at the electronic matching radius $r_m$. EDFT projects the pole-free local sine and cosine matrices at the energy in Eq.~\eqref{eq:right-channel-energy}, whereas the simpler but cruder EIFT performs the same projection after freezing the body-frame input energy at $\mathcal E_{\mathrm{ref}}=0.010\,\Ha$.  The ionic vibrational multiplets are designated by $(v_2,|\ell_2|)$, where $v_2$ counts quanta in the doubly degenerate mode and $\ell_2$ is its vibrational angular-momentum quantum number. Thus $(0,0)$ denotes the vibrational ground state. The benchmark examines three transitions from $(0,0)$ to $(1,1)$, $(2,0)$, and $(3,1)$. The $(1,1)$ and $(3,1)$ transitions probe Jahn--Teller-active bending excitation, whereas $(2,0)$ primarily samples the diagonal $p\Pi$ interaction. We compare raw probabilities and their derived cross sections, integrated excitation probabilities, resolved resonance positions, and bound levels. The objective is to test the energy-dependent frame-transformation theory for a model of an electron collision with a triatomic molecule, within a truncated ionic vibrational Hilbert space, not to provide recommended rate coefficients for astrochemical modeling.  Note, for instance, that our model omits the possibility of dissociative recombination, which will be addressed in a future study.

\section{Vibrational and electronic channel space}
\label{sec:channel-space}

\subsection{Bending functions and ionic thresholds}
\label{sec:coordinates}

We use the dimensionless normal coordinates adopted in the
$\mathrm{H}_3^+$ MQDT literature~\cite{KokooulineGreene2003,Kokoouline2010}.
With the symmetric stretch fixed at its equilateral equilibrium
value, the two remaining normal coordinates have the same
vibrational frequency and are sometimes referred to as ``bending''
and ``asymmetric stretch''. To describe the Jahn--Teller interaction,
we use polar coordinates in this two-dimensional space, with
bending amplitude $\rho$ and bending angle
$\phi$~\cite{KokooulineGreene2003}. We refer to these as the two
``bending coordinates''. Their Cartesian components are
$Q_x=\rho\cos\phi$ and $Q_y=\rho\sin\phi$.
Appendix~\ref{app:calibration} relates these coordinates to the
three bond lengths. We denote the radial coordinate of the
incident electron by $r$.

The normalized circular bending functions are
\begin{align}
 \Phi_{nm}(\rho,\phi)&=\frac{R_{n|m|}(\rho)}{\sqrt{2\pi}}e^{im\phi},
 \qquad Q=2n+|m|,\label{eq:bending-basis}\\
 R_{n|m|}(\rho)&=
 \left[\frac{2n!}{(n+|m|)!}\right]^{1/2}
 \rho^{|m|}e^{-\rho^2/2} L_n^{|m|}(\rho^2).
 \label{eq:bending-radial}
\end{align}
Here $n=0,1,\ldots$ labels radial excitation in the two-dimensional oscillator, and $m=\ell_2$ is the signed vibrational angular-momentum quantum number. \mbox{Thus $(Q,|m|)=(v_2,|\ell_2|)$.} The radial functions are normalized with measure $\rho\,\dd\rho$. An electron--ion channel is $a=(n_a,m_a,\Lambda_a)$, with wave function $\Phi_{n_am_a}(\rho,\phi)\ket{\Lambda_a}$ and electronic projection $\Lambda_a=\pm1$ in the $p\Pi$ doublet.

\begin{samepage}
With the ionic ground level as the zero of energy, the bending
Hamiltonian in these dimensionless coordinates is
\begin{equation}
 H_{\rm bend}^+=\frac{\omega_2}{2}
 \left(-\frac{\partial^2}{\partial Q_x^2}
       -\frac{\partial^2}{\partial Q_y^2}+\rho^2-2\right).
 \label{eq:bending-hamiltonian}
\end{equation}
\end{samepage}
We set the oscillator spacing $\omega_2$ to the bending fundamental
of $2521\,\cmn$ listed in Table~1 of Ref.~\cite{Kokoouline2010}
($\hbar=1$). Every ionic threshold is an eigenvalue of this oscillator,
\begin{equation}
 E_a^+=Q_a\omega_2,\qquad Q_a=2n_a+|m_a|.
 \label{eq:bending-thresholds}
\end{equation}
We label vibrational levels by $(Q,|m|)$. The excitation thresholds
are $2521\,\cmn$ for $(1,1)$, $5042\,\cmn$ for $(2,0)$, and
$7563\,\cmn$ for $(3,1)$. We use Eq.~\eqref{eq:bending-thresholds} in the coupled Hamiltonian, in the frame transformation, and in the exterior channel energies.
Energies in the scattering equations are in atomic units unless stated
otherwise. For incidence from $(0,0)$, the collision energy equals $E$.

\subsection{Circular symmetry blocks}
\label{sec:J2-blocks}

For the angular integration, the electron--ion channel defined
in Sec.~\ref{sec:coordinates} is written as
\[
 \Phi_{nm}(\rho,\phi)\ket{\Lambda}
 = R_{n|m|}(\rho)\ket{m,\Lambda},
 \qquad
 \ket{m,\Lambda}=\frac{e^{im\phi}}{\sqrt{2\pi}}\ket{\Lambda}.
\]
Here $\Lambda=\pm1$ is the projection of the electronic orbital
angular momentum on the body-fixed axis normal to the molecular
plane. The radial factor $R_{n|m|}(\rho)$ enters the remaining
bending integral in Eq.~\eqref{eq:projected-Mbend}. The diagonal interaction is independent of $\phi$ and
gives the angular factor
$\delta_{\Lambda_a,\Lambda_b}\delta_{m_a,m_b}$.

In the fixed circular diabatic basis, the angular operator in
the off-diagonal Jahn--Teller interaction is
\begin{equation}
 \hat A_{\rm JT}(\phi)
 = e^{i\phi}\lvert+1\rangle\langle-1\rvert
 + e^{-i\phi}\lvert-1\rangle\langle+1\rvert .
 \label{eq:angular-selection}
\end{equation}
Its matrix elements are
\begin{equation}
\begin{aligned}
 \Xi_{ab}
 &=\langle m_a,\Lambda_a\rvert
    \hat A_{\rm JT}
    \lvert m_b,\Lambda_b\rangle\\
 &=\delta_{\Lambda_a,+1}\delta_{\Lambda_b,-1}
   \delta_{m_a,m_b+1}\\
 &\quad+\delta_{\Lambda_a,-1}\delta_{\Lambda_b,+1}
   \delta_{m_a,m_b-1}.
\end{aligned}
 \label{eq:JT-selector}
\end{equation}
The first term connects $(m,-1)$ to $(m+1,+1)$, and the
second gives the reverse coupling. Thus every nonzero angular
matrix element satisfies $2(m_a-m_b)=\Lambda_a-\Lambda_b$,
and the signed integer
\begin{equation}
 J_2=2m-\Lambda
 \label{eq:J2-conserved}
\end{equation}
is conserved. With our angular convention, $J_2/2$ is the
half-odd-integer pseudorotation quantum number of the circular
Jahn--Teller model~\cite{FosterJonas2017}.

For incidence from $m=0$, the electronic projections $\Lambda=-1$
and $+1$ give $J_2=+1$ and $-1$, respectively. Reversing both
$m$ and $\Lambda$ interchanges the blocks, which give identical
excitation probabilities and bound levels. It is therefore sufficient to solve the $J_2=+1$ block, with
$(m,\Lambda)=(0,-1)$ for even $Q$ and $(1,+1)$ for odd $Q$. There is one channel per oscillator
shell, giving 22 channels at $Q_{\max}=21$. Molecular rotation
and nuclear spin are omitted, and we impose no proton-exchange
restrictions on $m$.

\begin{figure}[!htbp]
\centering
\includegraphics[width=\columnwidth]{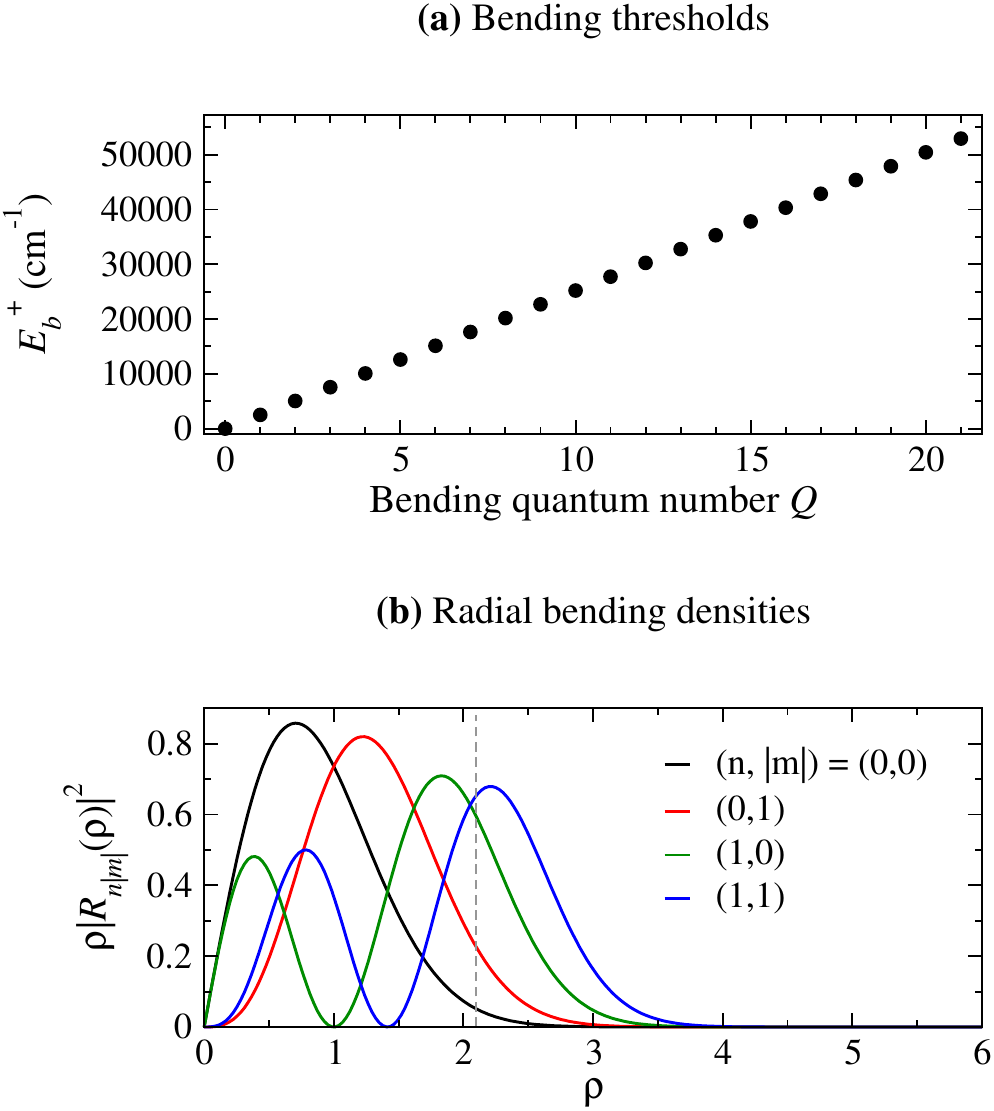}
\caption{Bending basis. (a) Ionic energies relative to $(0,0)$.
(b) Radial densities of the initial and three final bending states,
labeled by the radial and angular quantum numbers $(n,|m|)$.
The level labels in the text use $(Q,|m|)$ with $Q=2n+|m|$.
The vertical line in (b) marks the upper limit of the electronic fit,
$\rho=2.1$.}
\label{fig:nuclear-structure}
\end{figure}

\section{Fixed-nuclei scattering in the bending model}
\label{sec:electronic-model}

When a $p$-wave electron collides with H$_3^+$ in the body frame with quantization axis $\hat z$ chosen normal to the plane containing the nuclei, the Jahn-Teller physics being modeled here is limited to the $\Lambda=1$ and $-1$ projections of the electron orbital angular momentum onto the $z$-axis.  The MQDT model used by \cite{StaibDomcke1990,KokooulineGreene2003} and later studies assumed a 2$\times$2 reaction matrix with indices $\Lambda= \pm1$ that describes the electron-ion scattering, dependent on the nuclear coordinates $\rho,\phi$.  For the present benchmarking study, we design a two-channel potential energy function with also a dependence on the electron distance $r$ from the molecular center.  We then diagonalize this Hamiltonian ``essentially exactly'' and compare it with a solution that starts from Born-Oppenheimer fixed-nuclei scattering amplitudes and then frame transforms them into a final electron-molecule scattering matrix using the EDFT.

\subsection{Jahn--Teller interaction}
\label{sec:fixed-nuclei-interaction}

A key part of the electronic Hamiltonian is the combination of the radial kinetic energy, the $p$-wave centrifugal potential, and the Coulomb attraction to the molecular center.  This part is described by the reduced radial hydrogenic Hamiltonian
$h_0=-\tfrac12\dd^2/\dd r^2+\ell(\ell+1)/(2r^2)-1/r$,
with $\ell=1$, in atomic units.  (In the R-matrix calculations, we use instead the usual Bloch-operator modified kinetic term, i.e. $-d^2/dr^2 \rightarrow \overleftarrow{\frac{d}{dr}} \overrightarrow{\frac{d}{dr}}$.)

At fixed nuclear geometry, the
short-range non-Coulombic part of the potential energy function is written in the form $W(r)M_\Pi(\rho,\phi)$, with
\begin{align}
 W(r)&=W_0r\exp[-r^2/(2\gamma^2)],\nonumber\\
 M_\Pi(\rho,\phi)&=
 \begin{pmatrix}
 U_\Pi(\rho)&C_{\rm JT}(\rho)e^{i\phi}\\
 C_{\rm JT}(\rho)e^{-i\phi}&U_\Pi(\rho)
 \end{pmatrix}.
 \label{eq:Mpi}
\end{align}
Here $\gamma=1\,\abohr$, $W_0=1\,\Ha/\abohr$ and the ordered
electronic basis is $(\Lambda=+1,-1)$. In this basis, the off-diagonal part of $M_\Pi$ is
$C_{\rm JT}(\rho)$ times the matrix of the angular operator $\hat A_{\rm JT}(\phi)$ defined in Eq.~\eqref{eq:angular-selection}. This coupling matrix can be viewed as the angular matrix elements of the electron-ion potential energy function in the electronic spherical harmonic basis set $\{Y_{\ell,\Lambda=1},Y_{\ell,\Lambda=-1}\}$. 

If treated in standard Born-Oppenheimer theory, the calculation would focus on the nuclear motion on potential surfaces for each principal quantum number $N$ that are associated with the two electronic eigenvalues of $M_\Pi$, namely $U_\Pi\pm C_{\rm JT}$.  These produce a  splitting linear in $\rho$ near  $\rho=0$ that is characteristic of the 
$E\otimes e$ Jahn--Teller interaction~\cite{LonguetHiggins1958}.  When combined with $h_0$, this gives an infinite tower of conical intersections in the potential surfaces which could be labeled $2p\pi_\pm$, $3p\pi_\pm$, etc., whose nonadiabatic couplings become infinitely strong at $\rho \rightarrow 0$.\cite{kokoouline2004triatomic}  

The present model is designed to be approximately the same for small $\rho$ as that developed to describe the $Np\pi$ states of H$_3$ by \cite{Mistrik2000}.  It is chosen to have the following form: 
\begin{align}
 D_4(\rho)&=[1+(\rho/5)^4]^{-1},\nonumber\\
 U_\Pi(\rho)&=(\beta_0+\beta_2\rho^2)D_4(\rho),\nonumber\\
 C_{\rm JT}(\rho)&=\lambda_0\rho D_4(\rho).
 \label{eq:bending-interaction}
\end{align}
Our approach carries out three separate collision and spectroscopic calculations using these same electron-ion interaction potentials.
Figure~\ref{fig:interaction} shows where the damping factor $D_4(\rho)$ changes the
interaction appreciably from that of \cite{Mistrik2000} beyond about $\rho \approx 2.5$.  

Section~\ref{sec:calibration} describes how we set the interaction
coefficients from the equilateral quantum defect and the reference
Rydberg curves.

The solution of the fixed-$\rho,\phi$ reaction matrix $K(\mathcal E,\rho,\phi)$ is needed for the frame transformation calculations (EIFT and EDFT), but not for the DIRECT calculation.  After rescaling the radial solutions by $r$, the electronic Hamiltonian operator is simply 
\begin{equation} 
{\cal H}=h_0(r) {\bf 1} + W(r){\bf M}_\Pi(\rho,\phi). 
\end{equation}

The variational trial function used to solve the fixed-nuclei electronic calculation has the structure:
\begin{equation}
    \Psi=\sum_{i}\sum_{s=\pm1}|\ell,\Lambda=s\rangle B_i(r) a_{i,s} .
    \label{eq:Psifixed}
\end{equation}
Note that the zero of the electronic fixed-nuclei energy $\mathcal E$ is chosen to coincide with the ionic potential surface at each $\rho,\phi$, whose coordinate-dependent part is $\tfrac12\omega_2\rho^2$ in this model. The $N_r$ B-spline basis functions are chosen to obey a vanishing boundary condition at $r=0$, and only the final basis function in each channel is nonzero at the electronic R-matrix boundary radius $r_m$ and set equal to unity there, i.e. $B_i(r_m)=\delta_{i,N_r}$.  The calculation starts by computing the Bloch-operator modified Hamiltonian matrix elements ${\cal H}_{is,i's'}$, the basis set radial overlap matrix $O_{i,i'}\delta_{s,s'}$, with $s,s'=\pm1$, and the surface matrix 
$({S}_{\mathrm{surf}})_{is,i's'}=\delta_{s,s'}\delta_{i,N_r}\delta_{i',N_r}$. For the calculation of the body-frame reaction matrix at energy $\mathcal E$, the $2N_r\times 2N_r$ system of linear equations takes the form in a.u.:
\begin{equation}
    2(\mathcal E O - {\cal H}) { \overrightarrow a} = b(\mathcal E,\rho,\phi) S_{\mathrm{surf}} { \overrightarrow a}.
\end{equation}
Here the eigenvalues $b$ are the negative inverse of the eigenvalues of the fixed-nuclei R-matrix.  This system can be solved by first finding generalized eigenvalues of ${\cal H}$ in the non-orthogonal basis, ${\cal H}{\cal A}_\lambda=\mathcal E_\lambda O {\cal A}_\lambda$ and then summing over all of the R-matrix poles, or by obtaining the boundary elements of the resolvent through a banded linear solve at each energy. The variational surface $R$ matrix is then~\cite{Greene1988}
\begin{equation}
  R_{s,s'}(\mathcal E,\rho,\phi)= \frac{1}{2} [({\cal H} - \mathcal E O)^{-1}]_{N_rs,N_rs'}.
  \label{eq:surface-R}
\end{equation}

The fixed-nuclei energy-dependent MQDT reaction matrix $K$ is then computed by matching this R-matrix to Coulomb regular and irregular functions arranged as diagonal matrices which in this case, are proportional to the identity matrix, $f_\ell(\mathcal E,r),g_\ell(\mathcal E,r)$, i.e. $K(\mathcal E,\rho,\phi)=(f-f'R)(g-g'R)^{-1}$.  Equating its two eigenvalues to $\tan \pi \mu_\pm$ defines the eigen quantum defects.

In a realistic triatomic molecule, the fixed-nuclei reaction matrix can have a nontrivial dependence on the coordinate $\phi$, but here the only dependence on that nuclear coordinate is in the $e^{\pm i \phi}$ off-diagonal elements of $K$.  This is readily seen because changing the electronic channel functions from $\{Y_{\ell,\Lambda=1},Y_{\ell,\Lambda=-1}\}$ to either $\{Y_{\ell,\Lambda=1},e^{- i \phi}Y_{\ell,\Lambda=-1}\}$ or else $\{e^{ i \phi/2}Y_{\ell,\Lambda=1},e^{- i \phi/2}Y_{\ell,\Lambda=-1}\}$ results in a reaction matrix dependent only on the $\rho$ coordinate.  The calculations below remain in the diabatic basis that does not depend on $\rho,\phi$, however, which is usually preferable in conical intersection systems because it avoids the divergent nonadiabatic couplings at the symmetric geometry.

At $r_m$ both components use the same energy-normalized $p$-wave
Coulomb pair $f,g$, with $fg'-f'g=2/\pi$~\cite{Aymar1996}.
For negative $\mathcal E$ we use its real continuation, for which
$f\cos(\pi\nu)+g\sin(\pi\nu)$ decays, with
$\nu=(-2\mathcal E)^{-1/2}$. At $\mathcal E=\pm10^{-5}\,\Ha$,
the absolute Wronskian error was below $1.4\times10^{-14}$ at all
sampled radii from $0.3$ to $6\,\abohr$.

The starting point for the frame transformation calculations
described below is the energy- and geometry-dependent
$2\times2$ reaction matrix computed above. Following
Ref.~\cite{Hvizdos2025}, we use its eigenphases
$\Theta_\alpha=\pi\mu_\alpha$, with $\alpha=\pm1$, to construct the
local cosine and sine matrices. At $\rho=0$ the phases share the
value $\pi\mu_{\rm bg}(\mathcal E)$. We follow continuous
branches from the equilateral geometry, choosing the branch
near $\mu_0$ at threshold. The resulting cosine and sine
matrices remain finite at poles of $K$, and their elements
enter the vibrational projection described in
Sec.~\ref{sec:vibrational-projection}.

\subsection{Fit to Rydberg energy curves}
\label{sec:calibration}

\begin{figure}[!htbp]
\centering
\includegraphics[width=\linewidth]{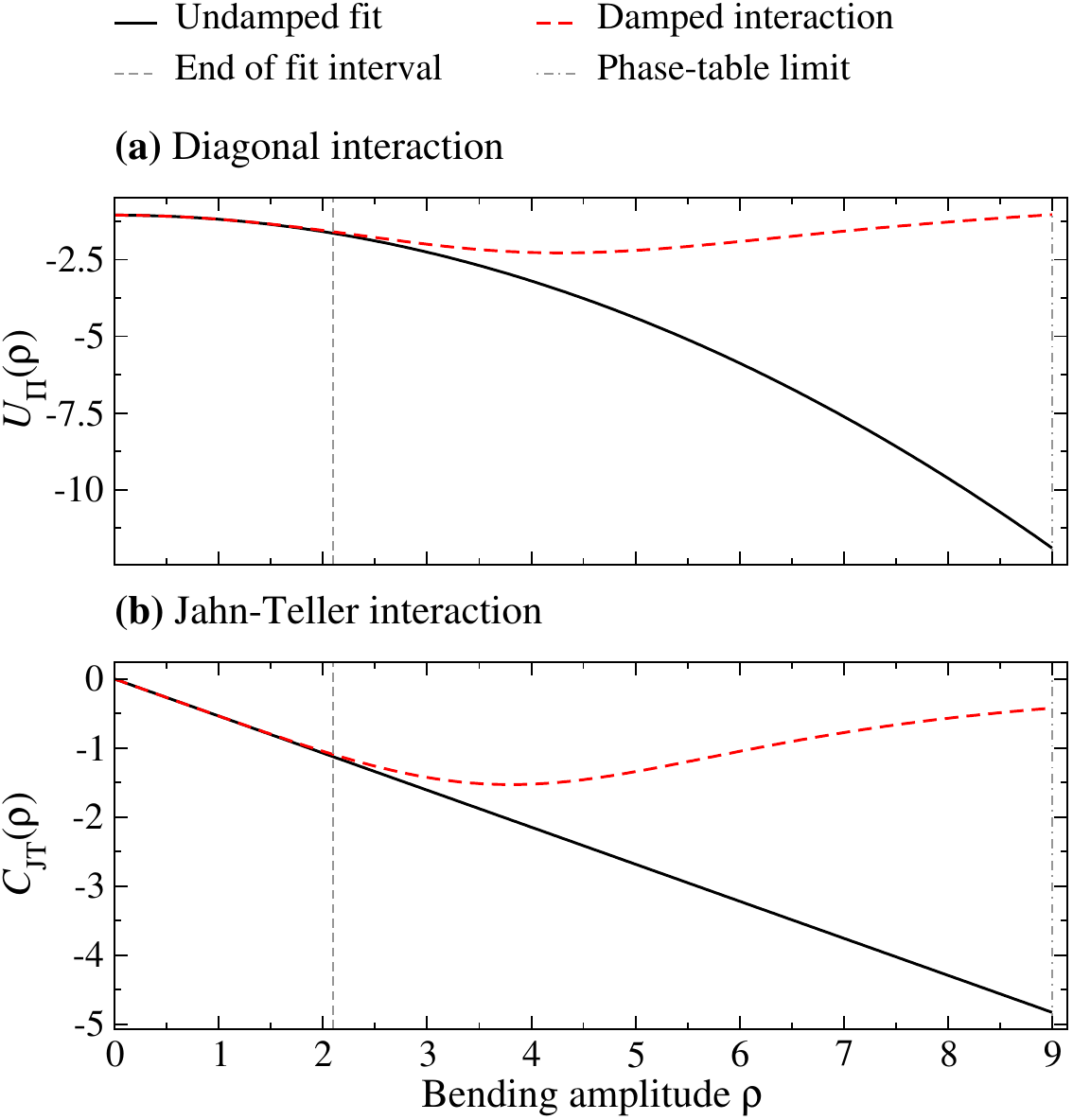}
\caption{(a) Diagonal coefficient $U_\Pi$ and (b) Jahn--Teller
coefficient $C_{\rm JT}$ as functions of $\rho$. Both coefficients are dimensionless, and
$W(r)$ supplies the energy scale. Each panel compares
the undamped fit with the interaction of Eq.~\eqref{eq:bending-interaction}.
The vertical lines mark the end of the fit interval ($\rho=2.1$)
and the edge of the phase table ($\rho=9$).}
\label{fig:interaction}
\end{figure}

The equilateral quantum defect fixes $\beta_0$. A fit to the
two branches of the $N=3$ and $N=4$ Rydberg series determines
$\beta_2$ and $\lambda_0$. Appendix~\ref{app:calibration}
gives the reference parameters and the fitting procedure. Figure~\ref{fig:interaction}
shows the diagonal and Jahn--Teller interactions with and without
damping.

\begin{figure*}[!tp]
\centering
\includegraphics[width=.80\textwidth]{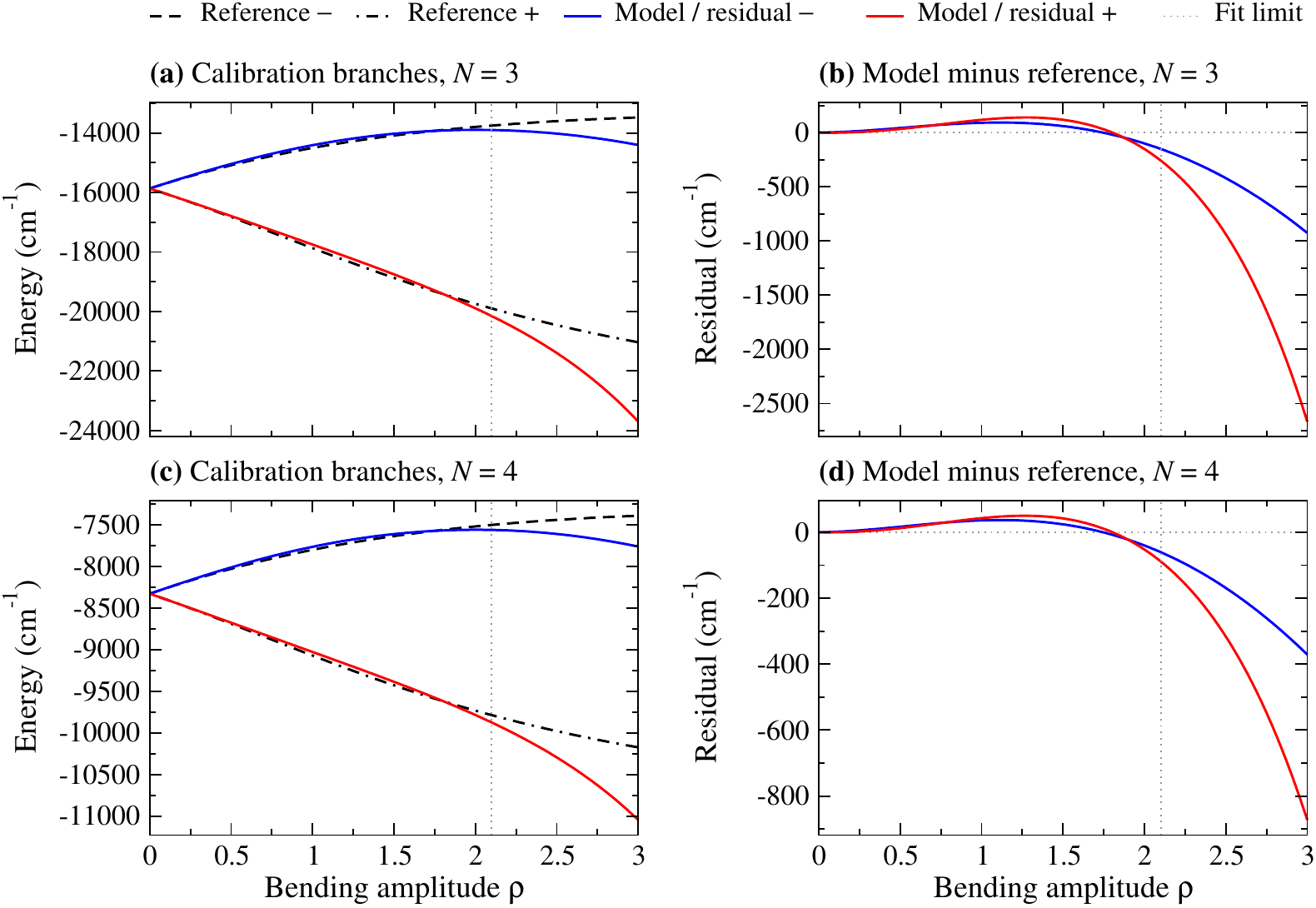}
\caption{Electronic energy curves used to set the short-range
interaction. Panels (a,c) compare the two reference branches with
the undamped model for principal quantum numbers 3 and 4.
Panels (b,d) show the corresponding differences between the model and reference
energies (model minus reference). The dotted vertical line at $\rho=2.1$ marks the
upper limit of the fit.}
\label{fig:fit}
\end{figure*}

Fitting the four reference curves over
$0\le\rho\le2.1$ gives
\begin{align}
 \beta_0&=-1.05195435,\qquad \beta_2=-0.13395767,\nonumber\\
 \lambda_0&=-0.53675607.
 \label{eq:interaction-fit}
\end{align}
The root-mean-square (RMS) and maximum absolute energy residuals
on the fitting grid are $61.1$ and $257.1\,\cmn$, respectively
(Fig.~\ref{fig:fit}). Appendix~\ref{app:calibration} gives the fit
procedure and compares excitation probabilities for fits through
$\rho=2.0$ and $2.1$. Unless otherwise specified, all three methods
use the coefficients of Eq.~\eqref{eq:interaction-fit}.

\begin{figure*}[!tp]
\centering
\includegraphics[width=.82\textwidth]{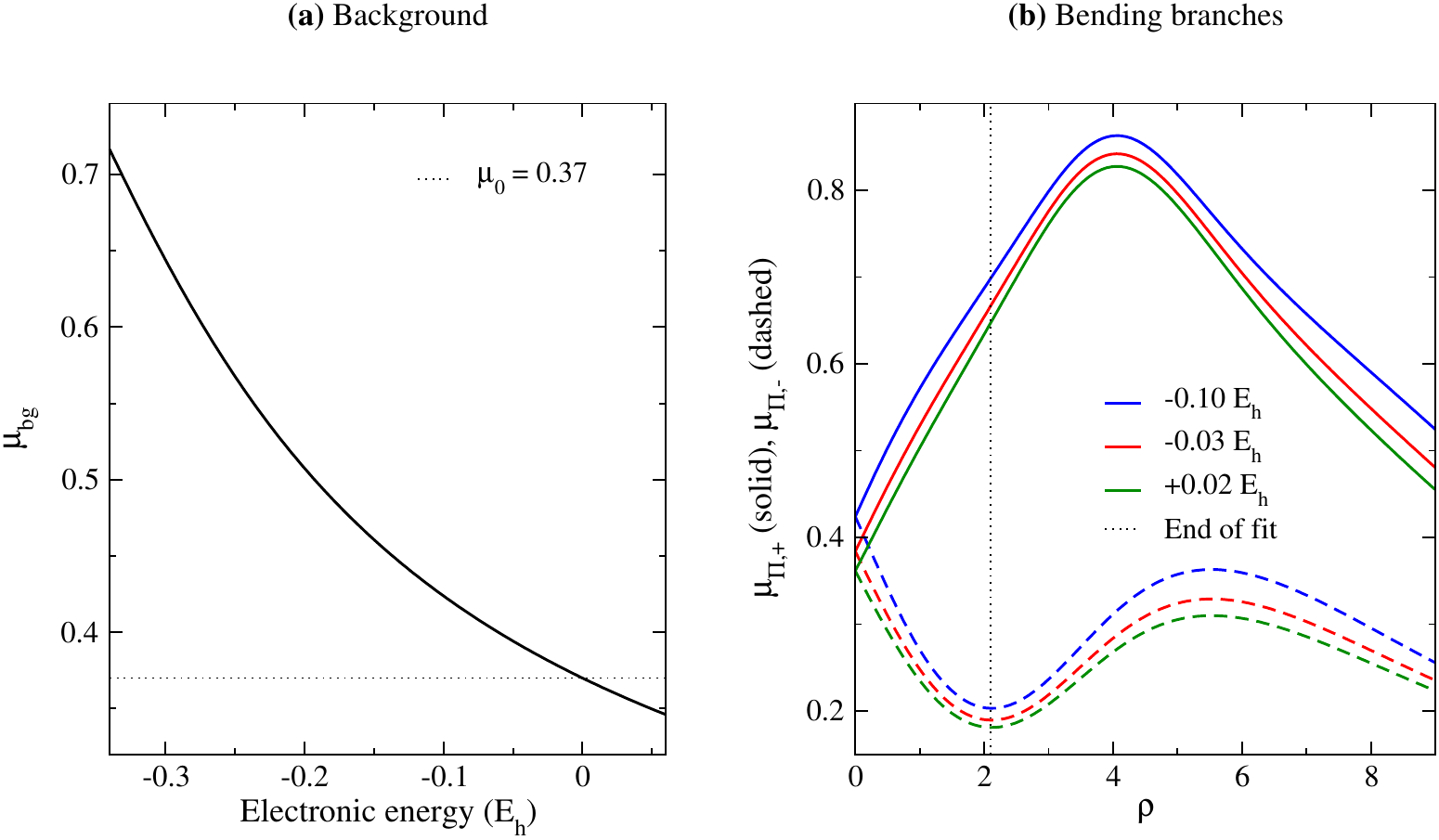}
\caption{(a) Equilateral $p\Pi$ quantum defect
$\mu_{\rm bg}(\mathcal E)$ and the value $\mu_0=0.37$ used in the fit.
(b) Quantum defects $\mu_{\Pi,\pm}=\Theta_\pm/\pi$ (solid for
$+$, dashed for $-$) at $\mathcal E=-0.10,-0.03,+0.02\,\Ha$.
The vertical line marks the upper bending amplitude used in the fit.}
\label{fig:phases}
\end{figure*}

Figure~\ref{fig:phases} shows the resulting fixed-nuclei quantum defects.

\section{Direct and frame-transformed calculations}
\label{sec:methods}

\subsection{Direct electron--bending calculation}
\label{sec:direct-reference}

DIRECT treats the electron radius and the ionic bending coordinates
in the same inner-region Hamiltonian. We use the variational
$R$-matrix construction of Sec.~\ref{sec:fixed-nuclei-interaction}.
The product-basis function labeled by $(i,a)$ is
$B_i(r)\Phi_{n_a m_a}(\rho,\phi)\ket{\Lambda_a}$, where
$a=(n_a,m_a,\Lambda_a)$ is the electron--vibration channel.
The electronic index $s=\pm1$ of the fixed-nuclei basis in
Eq.~\eqref{eq:Psifixed} is thus included in $a$ as $s=\Lambda_a$, with
$\ket{\Lambda_a}$ in the fixed circular basis of Eq.~\eqref{eq:Mpi}.

Writing $R_a(\rho)=R_{n_a|m_a|}(\rho)$ for the radial ionic
oscillator function, we integrate the short-range interaction
over the bending coordinates. For the off-diagonal term, the angular integral gives the factor $\Xi_{ab}$ defined in Eq.~\eqref{eq:JT-selector}. The resulting bending matrix is
\begin{align}
 M_{ab}^{\rm bend}
 &=\int_0^9 \rho\,\dd\rho\,R_a(\rho)R_b(\rho)
 \big[U_\Pi(\rho)\delta_{\Lambda_a\Lambda_b}\delta_{m_am_b}
 \nonumber\\[-1mm]
 &\hspace{35mm}{}+C_{\rm JT}(\rho)\Xi_{ab}\big].
 \label{eq:projected-Mbend}
\end{align}
We use the same 240-point Gauss--Legendre rule for all radial
bending integrals. The radial matrices $H_0$, $V_W$, and $O_{ij}$ are defined in
Eq.~\eqref{eq:radial-matrices}. The inner Hamiltonian and overlap
matrices are
\begin{align}
 \mathcal H_{ia,jb}
 &=\delta_{ab}\big[(H_0)_{ij}+E_a^+O_{ij}\big]
   +M_{ab}^{\rm bend}(V_W)_{ij},\nonumber\\
 O_{ia,jb}&=\delta_{ab}O_{ij}.
 \label{eq:direct-H-elements}
\end{align}
The thresholds $E_a^+$ are eigenvalues of the ionic bending
Hamiltonian that supplies the oscillator functions.

We solve the generalized eigenvalue problem
$\mathcal H\mathcal A_\lambda
=E_\lambda O\mathcal A_\lambda$
once for the symmetry block, with real eigenvectors orthonormal in
$O$. At the electronic matching radius $r_m$, the
condition $B_i(r_m)=\delta_{i,N_r}$ gives the surface amplitudes
$Y_{a\lambda}=(\mathcal A_\lambda)_{N_ra}$.

At total energy $E$, the surface $R$ matrix follows from the
same boundary elements of the resolvent as in
Sec.~\ref{sec:fixed-nuclei-interaction},
\begin{equation}
 \begin{aligned}
 R_{ab}(E)
 &=\tfrac12[(\mathcal H-EO)^{-1}]_{N_ra,N_rb}\\
 &=\tfrac12\sum_\lambda
   \frac{Y_{a\lambda}Y_{b\lambda}}{E_\lambda-E}.
 \end{aligned}
 \label{eq:spectral-R}
\end{equation}

At $r_m$, the Coulomb functions $f,g$ and their radial
derivatives are diagonal matrices, with channel $a$ evaluated
at the electron energy $E-E_a^+$. Matching the exterior solution
$f-gK$ gives
\[
 (g-Rg')K=f-Rf'.
\]
Let $U_{a\alpha}$ be the component in channel $a$ of the
orthonormal eigenvector $\alpha$ of the real symmetric
$K$, with eigenvalue $\tan\delta_\alpha$.
Applying the eigenphase construction of
Eq.~(8) of Ref.~\cite{Hvizdos2025} to this coupled reaction
matrix gives
\[
 \begin{aligned}
 C_{ab}
 &=\sum_\alpha U_{a\alpha}\cos\delta_\alpha\,(U^T)_{\alpha b},\\
 S_{ab}
 &=\sum_\alpha U_{a\alpha}\sin\delta_\alpha\,(U^T)_{\alpha b}.
 \end{aligned}
\]
The sine and cosine coefficients remain finite at poles of
the reaction matrix.

\subsection{Vibrational frame transformation}
\label{sec:vibrational-projection}

We use the simplified projection of Ref.~\cite{Hvizdos2025}
[Eqs.~(8)--(11)] for the two bending coordinates on a single
ionic potential surface. In the fixed circular basis,
$s=\Lambda=\pm1$ labels a basis component and
$\alpha=\pm1$ labels a branch of $M_\Pi(q)$, with
$q=(\rho,\phi)$. The normalized eigenvectors are
\[
 v_\alpha(\phi)=\frac{1}{\sqrt{2}}
 \begin{pmatrix}1\\\alpha e^{-i\phi}\end{pmatrix}.
\]
Let $\Theta_\pm=\pi\mu_\pm$ be the eigenphases defined by the
fixed-nuclei reaction matrix of
Sec.~\ref{sec:fixed-nuclei-interaction}. We follow their
continuous branches from the common equilateral value
$\pi\mu_{\rm bg}$. With $V=(v_+,v_-)$ and the dependence
on $(q,\mathcal E)$ left implicit, the local matrices are
\[
 \begin{aligned}
 C^{\rm loc}_{ss'}
 &=\sum_{\alpha=\pm1}V_{s\alpha}\cos\Theta_\alpha
    (V^\dagger)_{\alpha s'},\\
 S^{\rm loc}_{ss'}
 &=\sum_{\alpha=\pm1}V_{s\alpha}\sin\Theta_\alpha
    (V^\dagger)_{\alpha s'}.
 \end{aligned}
\]
At $\rho=0$, the two eigenphases coincide, so both matrices
are proportional to the identity. The eigenvectors
are used at fixed nuclear geometry to construct these matrices.
The vibrational projection and DIRECT both use the fixed
circular diabatic basis. Expressing the bending kinetic energy
in the geometry-dependent eigenbasis would introduce a
derivative coupling of magnitude $1/(2\rho)$, which diverges
at the conical intersection.

\begin{figure*}[!tp]
\centering
\includegraphics[width=.82\textwidth]{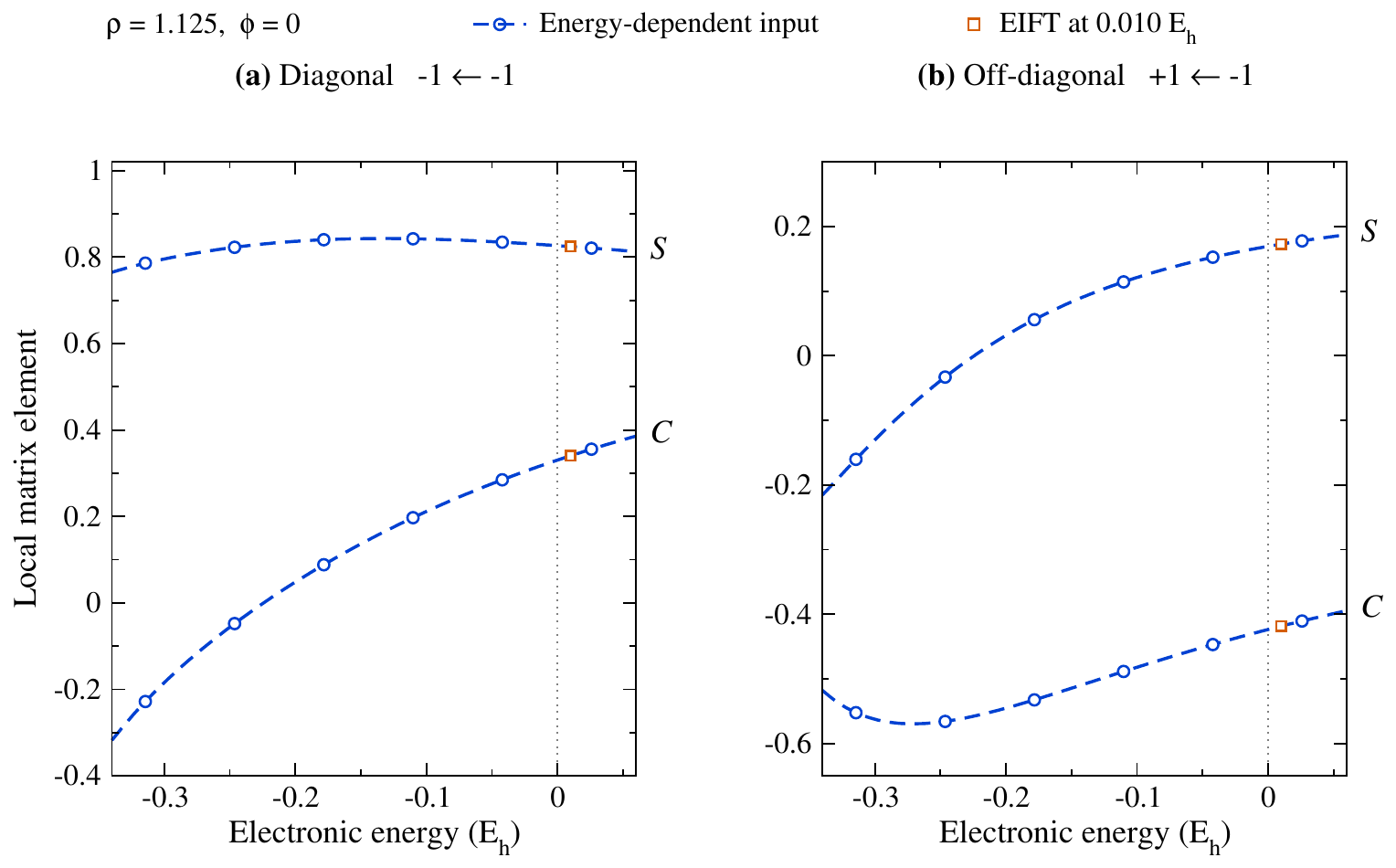}
\caption{Local cosine and sine matrix elements at $\rho=1.125$ and
$\phi=0$, before vibrational projection. For an incident electronic
component $\Lambda_b=-1$, panel (a) gives the diagonal elements
$C^{\rm loc}_{--},S^{\rm loc}_{--}$ and panel (b) the off-diagonal
elements $C^{\rm loc}_{+-},S^{\rm loc}_{+-}$ with $\Lambda_a=+1$.
Blue curves show the energy-dependent input and orange squares mark
the EIFT values at $\mathcal E_{\mathrm{ref}}=0.010\,\Ha$.}
\label{fig:local-cs}
\end{figure*}

For each solution column $b$, we evaluate both local matrices
at the electronic energy $\mathcal E=\mathcal E_b^X(E)$, with
\begin{equation}
 \mathcal E_b^X(E)=
 \begin{cases}
 E-E_b^+,&X=\mathrm{EDFT},\\
 \mathcal E_{\mathrm{ref}},&X=\mathrm{EIFT}.
 \end{cases}
 \label{eq:method-energy}
\end{equation}
The primary EIFT comparison uses
$\mathcal E_{\mathrm{ref}}=0.010\,\Ha$.
At the geometry shown in Fig.~\ref{fig:local-cs}, the diagonal
element of $C^{\rm loc}$ varies appreciably with electron energy,
and the off-diagonal element of $S^{\rm loc}$ changes sign.
Closed channels sample the negative-energy part of the local
matrices through $\mathcal E_b=E-E_b^+<0$ in EDFT.

Writing $\Phi_b(q)=\Phi_{n_bm_b}(q)$, the inner solution at
the electronic matching radius $r_m$ is represented by
\[
 \begin{aligned}
 \Psi_b^{X,\mathrm{in}}(r_m,q)
 &=\Phi_b(q)\sum_{\Lambda'=\pm1}\ket{\Lambda'}\\[-1mm]
 &\quad{}\times\big[f C^{\rm loc}(q,\mathcal E_b^X(E))\\
 &\hspace{17mm}{}-g S^{\rm loc}(q,\mathcal E_b^X(E))\big]_{\Lambda'\Lambda_b}.
 \end{aligned}
\]
For $r\ge r_m$, the same column is expanded in
the exterior channels as
\[
 \begin{aligned}
 \Psi_b^{X,\mathrm{out}}(r,q)
 &=\sum_a\Phi_a(q)\ket{\Lambda_a}\\[-1mm]
 &\quad{}\times\big[f_a(r)C_{ab}^X(E)-g_a(r)S_{ab}^X(E)\big].
 \end{aligned}
\]
Here $f_a(r)=f(E-E_a^+,r)$ and $g_a(r)=g(E-E_a^+,r)$ are
the Coulomb functions of Sec.~\ref{sec:fixed-nuclei-interaction}.
The solutions and their radial derivatives are matched at $r_m$.
The simplified projection takes the surface normalization to be
unity and approximates Wronskians between functions at different
energies by their equal-energy values. Projecting the
matching equations onto $\Phi_a(q)\ket{\Lambda_a}$ gives,
for $A=C$ or $S$,
\[
 A^X_{ab}(E)=
 \int_0^9\!\rho\,\dd\rho\int_0^{2\pi}\!\dd\phi\,
 \Phi_a^*(q)\,
 A^{\rm loc}_{\Lambda_a\Lambda_b}(q,\mathcal E_b^X(E))\,
 \Phi_b(q).
\]

To carry out the angular integral, we write the two-eigenvector
sum for $C^{\rm loc}$ explicitly in the circular basis,
\[
 C^{\rm loc}=\bar C I_2+\Delta C
 \begin{pmatrix}
 0 & e^{i\phi}\\
 e^{-i\phi} & 0
 \end{pmatrix},
\]
where $\bar C=(\cos\Theta_++\cos\Theta_-)/2$ and
$\Delta C=(\cos\Theta_+-\cos\Theta_-)/2$. The diagonal term gives
$\delta_{\Lambda_a,\Lambda_b}\delta_{m_a,m_b}$. The matrix
multiplying $\Delta C$ represents $\hat A_{\rm JT}(\phi)$,
so its angular projection gives the same matrix element
$\Xi_{ab}$ as in Eq.~\eqref{eq:JT-selector}. The remaining
radial integral is
\begin{align}
 C_{ab}^X(E)
 &=\int_0^9\rho\,\dd\rho\,R_a(\rho)R_b(\rho)
 \big[\bar C(\rho,\mathcal E_b^X)
 \delta_{\Lambda_a\Lambda_b}\delta_{m_am_b}\nonumber\\[-1mm]
 &\hspace{35mm}{}+\Delta C(\rho,\mathcal E_b^X)\Xi_{ab}\big].
 \label{eq:pPi-FT-explicit}
\end{align}

\begin{figure*}[!tp]
\centering
\includegraphics[width=.82\textwidth]{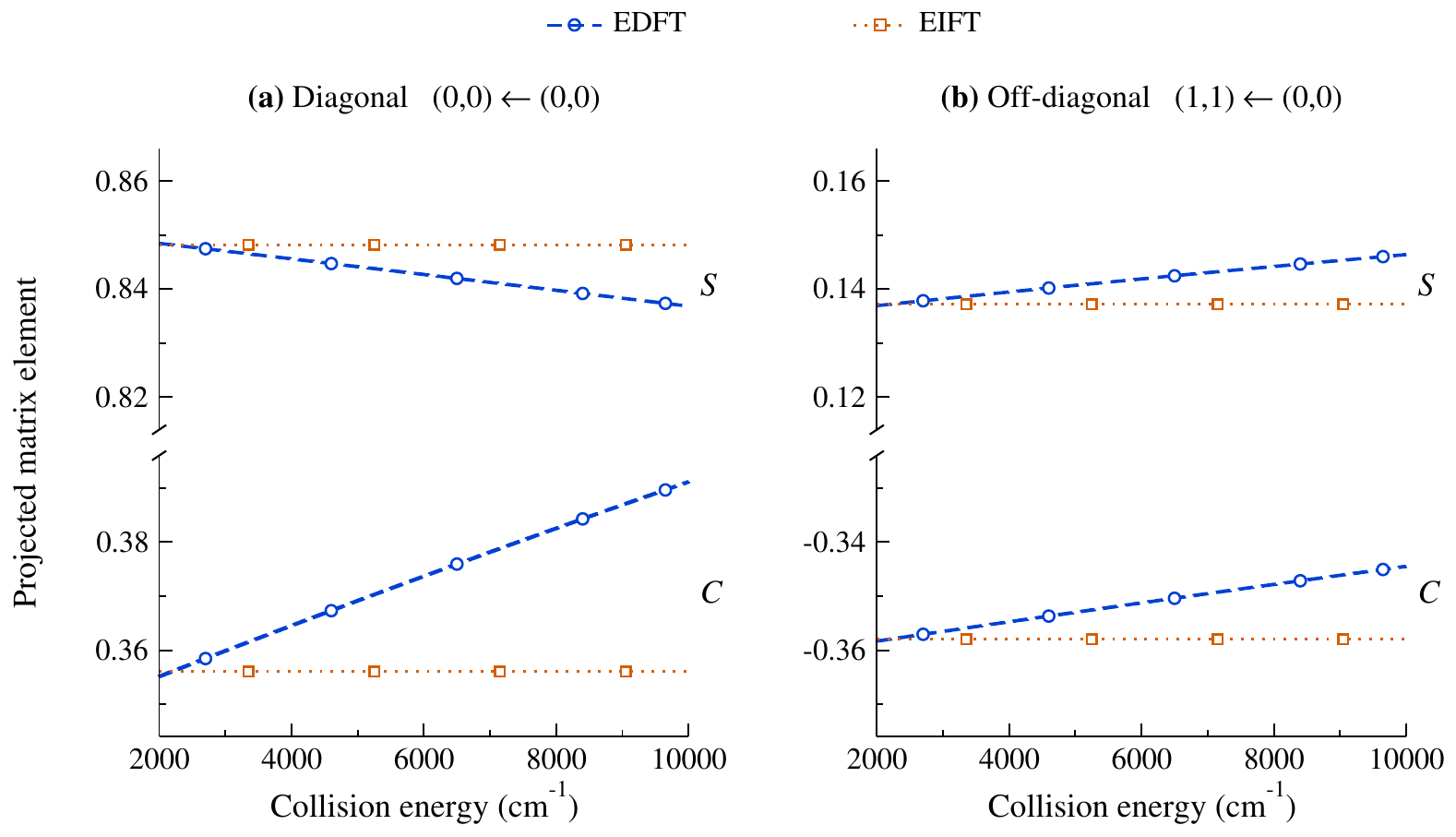}
\caption{Elements of the vibrationally projected cosine and sine
matrices before closed-channel elimination, for the incident
$(0,0)$ channel in the $J_2=+1$ block. Panel (a)
shows the diagonal element, and panel (b) the element coupling
$(0,0)$ to $(1,1)$. The matrix elements are dimensionless.
Each vertical axis has a break between $C$ and $S$. The EDFT
curves (blue circles) meet the constant EIFT values (orange
squares) where the incident electron energy equals
$\mathcal E_{\mathrm{ref}}=0.010\,\Ha$ (about $2195\,\cmn$).}
\label{fig:projected-cs}
\end{figure*}

Replacing $\cos\Theta_\pm$ by $\sin\Theta_\pm$ in $\bar C$
and $\Delta C$ gives the corresponding expression for
$S_{ab}^X$. For the incident ground channel,
Fig.~\ref{fig:projected-cs} shows a diagonal and an
off-diagonal element of each projected matrix.

\subsection{Physical scattering matrix and bound levels}

For each method, right-multiplying the exterior solution columns
by $C^{-1}$ gives the form $f-g\widetilde K$, with
$\widetilde K=SC^{-1}$, as in Eq.~(12) of Ref.~\cite{Hvizdos2025}.
We impose reciprocity by taking its symmetric part,
\begin{equation}
 K=\tfrac12(\widetilde K+\widetilde K^T).
 \label{eq:K-symmetrization}
\end{equation}
In EDFT the electron energy used in the projection depends
on the column. In EIFT the energy is the same for all
columns and the projected $C$ and $S$ are symmetric.
Their product $SC^{-1}$ can still be asymmetric because
$C$ and $S$ need not commute.

A channel $a$ is open for $E>E_a^+$. We denote the open
and closed channel sets by $o$ and $c$, respectively.
For each closed channel, the effective quantum number is
$\nu_a=[2(E_a^+-E)]^{-1/2}$ in atomic units. Eliminating
the growing Coulomb component in the closed channels
gives~\cite{Aymar1996}
\begin{equation}
 K_{oo}^{\rm phys}=K_{oo}-K_{oc}
 [K_{cc}+\tan(\pi\bm\nu_c)]^{-1}K_{co},
 \label{eq:closed-channel-elimination}
\end{equation}
where $\bm\nu_c$ is the diagonal matrix of closed-channel
effective quantum numbers.

We evaluate Eq.~\eqref{eq:closed-channel-elimination} in
sine and cosine form by including a factor
$\cos(\pi\nu_a)$ in each closed-channel equation. This
avoids evaluating tangent poles. Closed-channel elimination
preserves the symmetry of $K$ in exact arithmetic. We
symmetrize $K_{oo}^{\rm phys}$ again to remove roundoff
asymmetry before forming
\begin{equation}
 S^{\rm phys}=(I+iK_{oo}^{\rm phys})(I-iK_{oo}^{\rm phys})^{-1}.
 \label{eq:physical-S}
\end{equation}

The incident ion is in the vibrational state $(0,0)$.
For each incident electronic projection $\Lambda_i$, we
sum over the outgoing channels with final vibrational label
$f\in\{(1,1),(2,0),(3,1)\}$. We then average over the
three incident $p$-wave projections $\Lambda_i=0,\pm1$,
as in Ref.~\cite{Kokoouline2010}. The decoupled $p\sigma$
component is independent of bending in this model, so the
$\Lambda_i=0$ excitation probability is zero. The two $p\Pi$
blocks each have one outgoing channel for $f$ and give
equal excitation probabilities. The two equal contributions
divided by three give the factor $2/3$. 

With $i(\Lambda_i)$ the entrance channel for projection
$\Lambda_i$ and $S^{(+)}$ the physical scattering matrix in
the $J_2=+1$ block, the projection-averaged probability is
\begin{align}
 P_{(0,0)\to f}(E)
 &=\tfrac13\sum_{\Lambda_i=0,\pm1}\sum_{a:\,(Q_a,|m_a|)=f}
 |S^{\rm phys}_{a,i(\Lambda_i)}(E)|^2 \nonumber\\
 &=\tfrac23|S^{(+)}_{f,(0,0)}(E)|^2.
 \label{eq:vibrational-average}
\end{align}

The initial ionic threshold is zero, so $E$ is the collision energy
and $k^2=2E$ in atomic units. The resulting $p$-wave cross section
is~\cite{AyouzKokoouline2016}
\begin{equation}
 \sigma_{(0,0)\to f}(E)
 =\frac{\pi}{k^2}(2\ell+1)P_{(0,0)\to f}(E)
 =\frac{3\pi}{2E}P_{(0,0)\to f}(E).
 \label{eq:cross-section}
\end{equation}
With $E$ in hartree, $\sigma$ is in $\abohr^2$.

Below the lowest ionic threshold, all channels are closed. With
$\bm\nu=\operatorname{diag}_a(\nu_a)$ and the symmetric reaction
matrix $K(E)$ of Eq.~\eqref{eq:K-symmetrization}, eliminating the
growing Coulomb component in every channel gives the bound-level
condition
\begin{equation}
 [\sin(\pi\bm\nu)+\cos(\pi\bm\nu)K(E)]\bm a=0
 \label{eq:bound-secular}
\end{equation}
for a nonzero vector $\bm a$. We label the levels by
$\nu_{00}=(-2E)^{-1/2}$, measured relative to the ground ionic
threshold. Appendix~\ref{app:bound-identification} compares the
results with those obtained from the original $C,S$ pair.

\section{Numerical implementation and validation}
\label{sec:numerical}

\subsection{Basis and energy grids}
For the reduced electronic radial function, we use degree-five
$B$ splines on $[0,r_m]$, with $r_m=6\,\abohr$~\cite{Martin1999}. The 69 knot intervals are uniform in $\sqrt r$.
The splines vanish at the origin and the basis includes the spline
with nonzero value at $r_m$. Here $H_0$ is the matrix of the reduced radial operator $h_0$.
The radial integrals run from $0$ to $r_m$
\begin{align}
 O_{ij}&=\int B_iB_j\,\dd r,\qquad
 (V_W)_{ij}=\int B_i W B_j\,\dd r,\nonumber\\
 (H_0)_{ij}&=\tfrac12\int B_i'B_j'\,\dd r
 +\int B_i\left(\frac{1}{r^2}-\frac{1}{r}\right)B_j\,\dd r .
 \label{eq:radial-matrices}
\end{align}
Radial integrals are evaluated with an 18-point Gauss--Legendre rule on each knot interval.

For interpolation, we subtract the common equilateral phase from
each continuously followed eigenphase,
\begin{equation}
 \eta_\alpha(\rho,\mathcal E)=
 \Theta_\alpha(\rho,\mathcal E)-\pi\mu_{\rm bg}(\mathcal E).
 \label{eq:res-phase}
\end{equation}

Refs.~\cite{StaibDomcke1990,Mistrik2000,KokooulineGreene2003} used a related phase convention for the Rydberg
states of $\mathrm H_3$. The phase table
contains 48 equally spaced energies from $-0.340$ to $+0.060\,\Ha$
and 121 equally spaced amplitudes from 0 to 9, covering the entire
nuclear integration interval. We interpolate $\mu_{\rm bg}$ with a
shape-preserving cubic in energy, and the continuously followed
$\eta_\alpha$ linearly in $\rho$ and $\mathcal E$. Restoring the common
phase gives $\Theta_\alpha$ at every quadrature point and channel energy.

Table~\ref{tab:numerical-parameters} lists the parameters for the
three-method comparison. We varied the bending basis, electronic matching radius, bending
integration range, quadrature, and phase table
(Appendix~\ref{app:convergence}). Increasing $Q_{\max}$ from 19 to
21 changed the integrated probability by up to $0.260\%$ in the
three energy windows defined in Sec.~\ref{sec:raw-observables}.
On a separate
sample of 27 collision energies the largest pointwise change was
$0.91\%$ of the maximum sampled probability for the same method and
transition.

All three methods use the same 19\,439 collision energies from
2000 to $10\,000\,\cmn$. Outside these three windows, the regular
spacing is
$0.5\,\cmn$, with additional points on both sides of each
threshold. Points exactly at threshold are omitted. Within each
of the three intervals, 3073 points are equally spaced in the
effective quantum number $\nu_c$. These intervals form part of
the grid used for all integrals and peak comparisons.

Refining the grid from 9720 to $19\,439$ energies changed the
full-spectrum integrals within each method by at most about
$0.074\%$ for probability and $0.067\%$ for cross section. We checked
the choice of a DIRECT peak in $(3,1)$ with two additional local
refinements (Appendix~\ref{app:convergence}).

\begin{table}[t]
\caption{Parameters used for the bending benchmark. The electronic radius $r_m$ is in bohr. The bending coordinate
$\rho$ is dimensionless.}
\label{tab:numerical-parameters}
\begin{ruledtabular}
\begin{tabular}{@{}ll@{}}
Quantity & Value \\
\hline
$Q_{\max}$ (channels in $J_2=+1$) & 21 (22) \\
Electronic matching radius $r_m$ & $6\,\abohr$ \\
Spline degree, knot intervals & 5, 69 \\
Quadrature points per knot interval & 18 \\
Bending box and phase-table limit & $\rho_{\rm box}=\rho_{\rm tab}=9$ \\
Bending quadrature points & 240 \\
Phase table (energies $\times$ geometries) & $48\times121$ \\
Electronic energy range ($\Ha$) & $-0.340$ to $0.060$ \\
EIFT reference energy $\mathcal E_{\mathrm{ref}}$ & $0.010\,\Ha$ \\
Collision energy range ($\cmn$) & 2000 to $10\,000$ \\
Collision energies & $19\,439$ \\
Points per window ($8\le\nu_c\le14$) & 3073 \\
Bound-level scan ($3\le\nu_{00}\le7$) & 2401 points \\
\end{tabular}
\end{ruledtabular}
\end{table}

\subsection{Fixed-nuclei and scattering-matrix checks}
\label{sec:scattering-checks}
After applying the same vibrational frame transformation,
the coupled two-channel calculation in the circular basis
and the separate radial calculations in the electronic
eigenbasis agree to within $2.19\times10^{-13}$ in every
element of $C$ and $S$ on the tested grids.

Before symmetrization, the relative asymmetry
$\|\widetilde K-\widetilde K^T\|_{\rm F}/
\|\widetilde K\|_{\rm F}$ has median values over the $19\,439$ energies of
$3.0\times10^{-14}$, $0.098$, and $0.078$ for DIRECT,
EDFT, and EIFT, respectively. At all $19\,439$ collision energies, we compared the excitation
probabilities with both transpose symmetrizations applied and
with both omitted. The largest absolute changes in probability
over the three transitions were $1.18\times10^{-12}$ for DIRECT,
$0.0652$ for EDFT, and $0.00562$ for EIFT. The largest EDFT
change occurred for $(0,0)\to(2,0)$ at $7338\,\cmn$, where
symmetrization raised the probability from 0.0374 to 0.1026.
The DIRECT probability at that energy was 0.0265. At this grid point,
symmetrization moves the EDFT probability farther from DIRECT. At the
two neighboring energies, $7337.5$ and $7338.5\,\cmn$, the absolute
EDFT change for this transition was below 0.003.

\section{Results}
\label{sec:results}

\subsection{Energy dependence of the body-frame phases}
\label{sec:slope-result}
\begin{figure}[!tbp]
\centering
\includegraphics[width=\linewidth]{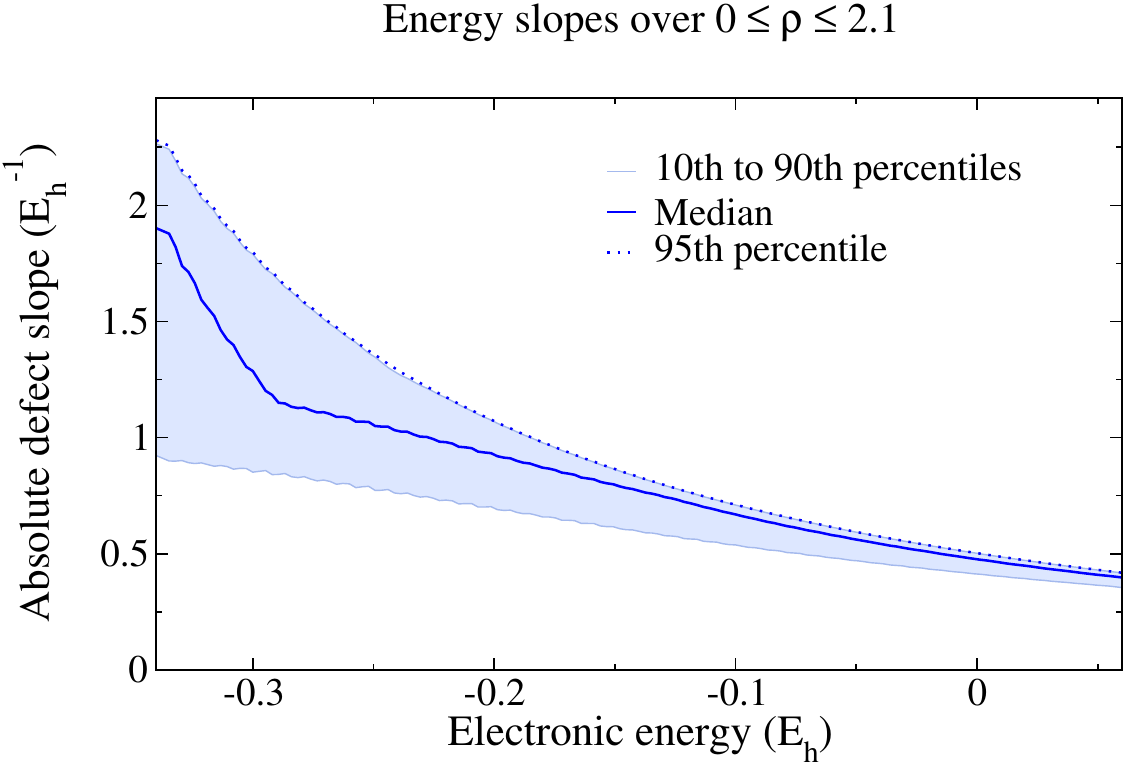}
\caption{Energy dependence of the body-frame $p\Pi$ defects.
At each electronic energy, we evaluate
$\max_{\pm}|\partial\mu_{\pm}/\partial\mathcal E|$ at 101
equally spaced geometries in $0\leq\rho\leq2.1$. The solid
curve gives the median over these geometries, the shaded band
the 10th to 90th percentiles, and the dotted curve the 95th
percentile.}
\label{fig:slopes}
\end{figure}

Figure~\ref{fig:slopes} gives the energy slopes of the two
body-frame defects over the fitted range of bending amplitudes.
Near zero electronic energy, the median of the larger absolute
slope at each geometry is about $0.48\,\Ha^{-1}$. The adjacent
harmonic thresholds are separated by $2521\,\cmn$, corresponding
to a typical phase difference of about $0.017$ rad at this slope.
Even a phase difference of this size can shift the position
of a narrow resonance.

\begin{figure*}[!tp]
\centering
\includegraphics[width=0.75\textwidth]{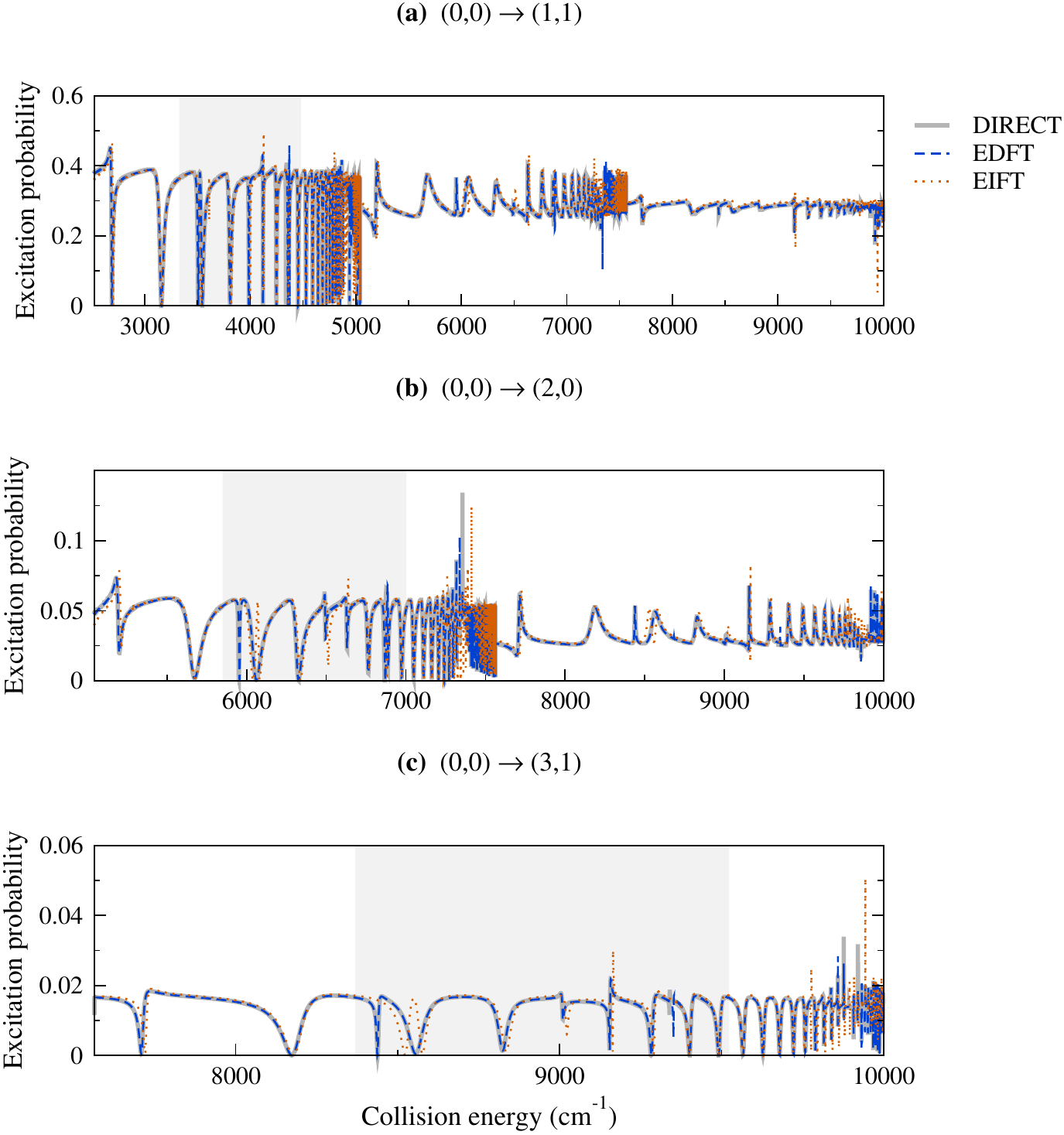}
\caption{Excitation probabilities from $(0,0)$ to (a) $(1,1)$,
(b) $(2,0)$, and (c) $(3,1)$ as functions of the collision energy.
The thick light-gray solid curves give DIRECT, the blue dashed
curves EDFT, and the orange dotted curves EIFT at
$\mathcal E_{\mathrm{ref}}=0.010\,\Ha$. Each spectrum is shown from
just above its excitation threshold on a linear probability scale.
The shaded intervals are enlarged in Fig.~\ref{fig:cross-sections}.}
\label{fig:probabilities}
\end{figure*}

\subsection{Excitation probabilities and cross sections}
\label{sec:raw-observables}
Figure~\ref{fig:probabilities} shows the excitation probabilities
from $(0,0)$ to $(1,1)$, $(2,0)$, and $(3,1)$. The transitions to $(1,1)$
and $(3,1)$ change $|m|$ from 0 to 1 and require the
off-diagonal Jahn--Teller coupling. For $(0,0)\to(2,0)$, the entrance and exit channels both have
$m=0$. The diagonal interaction can therefore excite the radial
bending motion. The $(1,1)$ excitation is the strongest.
The integral of the DIRECT probability from the excitation
threshold to $10\,000\,\cmn$ is about twelve times larger for
$(1,1)$ than for $(2,0)$ and about 67 times larger than for $(3,1)$.

\begin{figure*}[!tp]
\centering
\includegraphics[width=0.75\textwidth]{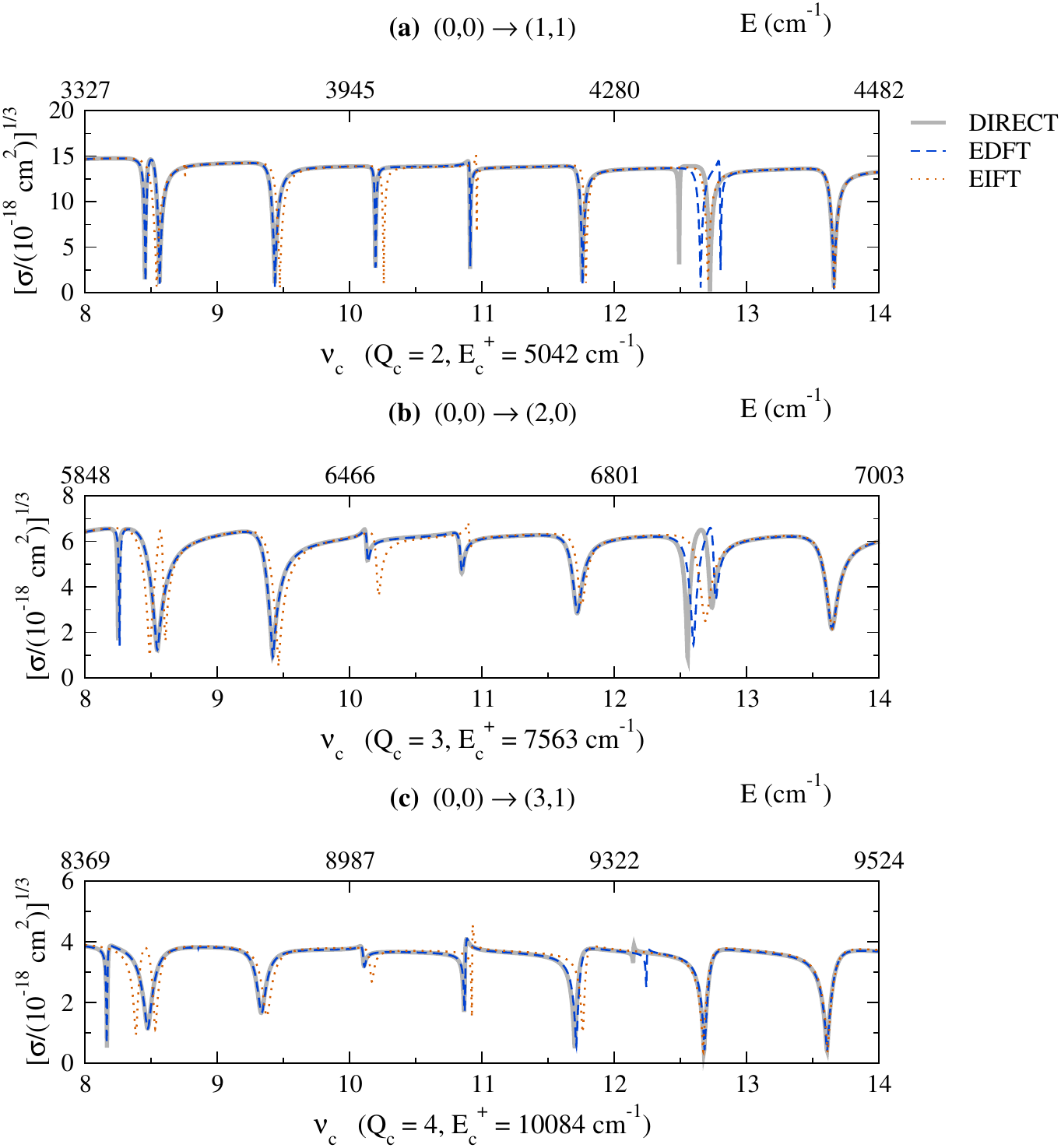}
\caption{$p$-wave excitation cross sections from Eq.~\eqref{eq:cross-section}.
The panels enlarge the shaded intervals of Fig.~\ref{fig:probabilities}
using the same line conventions.
The ordinate is $[\sigma/(10^{-18}\,\mathrm{cm}^2)]^{1/3}$.
The lower axis gives $\nu_c$ relative to the next harmonic
threshold $E_c^+=Q_c\omega_2$, with $Q_c=2$, 3, and 4
and thresholds of 5042, 7563, and $10\,084\,\cmn$ in
(a), (b), and (c), respectively. The upper axis gives the
corresponding collision energy. Each panel contains 3073
calculated points per method between $\nu_c=8$ and 14.}
\label{fig:cross-sections}
\end{figure*}

Figure~\ref{fig:cross-sections} shows the cross sections in one
interval below the next ionic threshold for each excitation.
Following Ref.~\cite{Hvizdos2025}, we plot the cube root of the
cross section against $\nu_c=[2(E_c^+-E)]^{-1/2}$, with the
energies in hartree. This choice separates successive members
of a Coulomb series as $E$ approaches $E_c^+$.
For example, in the $(2,0)$ spectrum around $\nu_c=10.1$, EDFT
closely follows the DIRECT minimum, whereas EIFT displaces it
and gives a deeper minimum. Some differences remain visible
even for EDFT, as in the structure near $\nu_c=12.6$ in the
same panel. Below we compare the full open interval of each
transition, identifying peaks on the collision-energy scale.

\clearpage
\subsection{Integrated excitation probabilities}
\label{sec:continuum-metrics}
\begin{figure}[!tbp]
\centering
\includegraphics[width=\columnwidth]{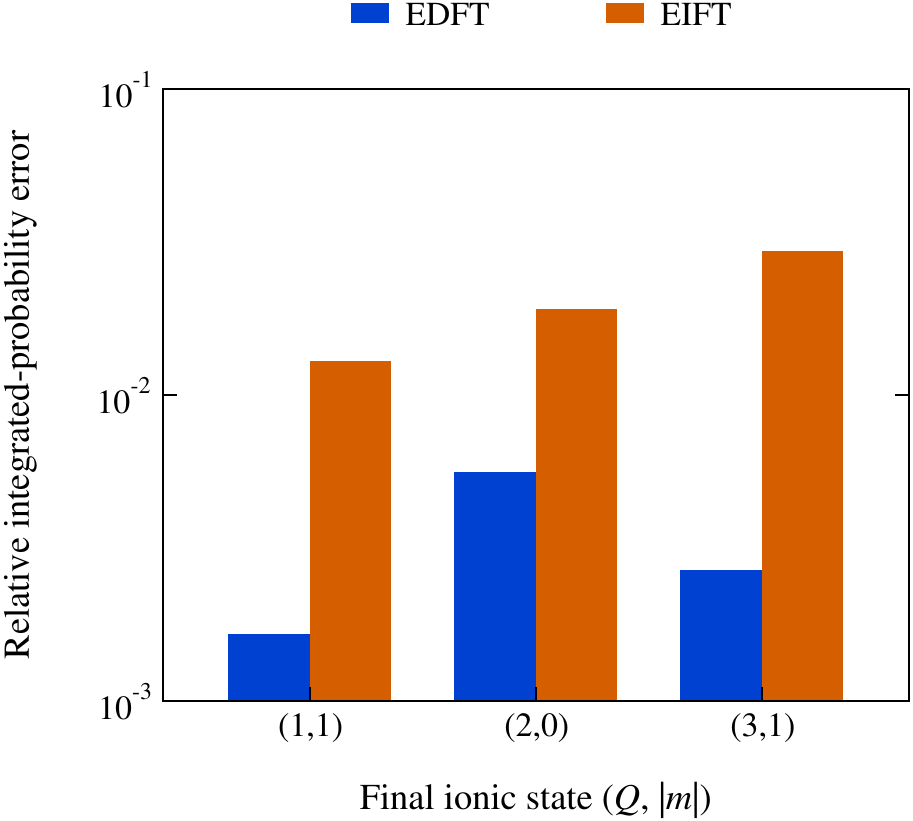}
\caption{Relative error in the integrated excitation probability
of Eq.~\eqref{eq:integrated-strength} for each transition, with the
DIRECT integral as the denominator. Blue bars show EDFT and orange
bars show EIFT at $\mathcal E_{\mathrm{ref}}=0.010\,\Ha$.
The ordinate is dimensionless and logarithmic.}
\label{fig:continuum-summary}
\end{figure}

Let $P_X^{(f)}(E)$ denote the excitation probability
$P_{(0,0)\to f}(E)$ of Eq.~\eqref{eq:vibrational-average}
for method $X$. We define
\begin{equation}
 \mathcal I_X^{(f)}
 =\int_{E_f^+}^{E_{\max}}P_X^{(f)}(E)\,\dd E,
 \qquad E_{\max}=10\,000\,\cmn .
 \label{eq:integrated-strength}
\end{equation}
Since the collision energy in this integral is expressed in $\cmn$, $\mathcal I_X^{(f)}$ has units of $\cmn$. The relative error is $|\mathcal I_X^{(f)}-\mathcal I_{\rm dir}^{(f)}|/
\mathcal I_{\rm dir}^{(f)}$.
With symmetrized reaction matrices and an EIFT reference energy of
$0.010\,\Ha$, the error ranges from $0.17\%$ to $0.56\%$ for EDFT
and from $1.3\%$ to $3.0\%$ for EIFT (Fig.~\ref{fig:continuum-summary}).

\subsection{Resolved resonance positions}
\label{sec:resonance-result}
\begin{figure*}[!tp]
\centering
\includegraphics[width=0.86\textwidth]{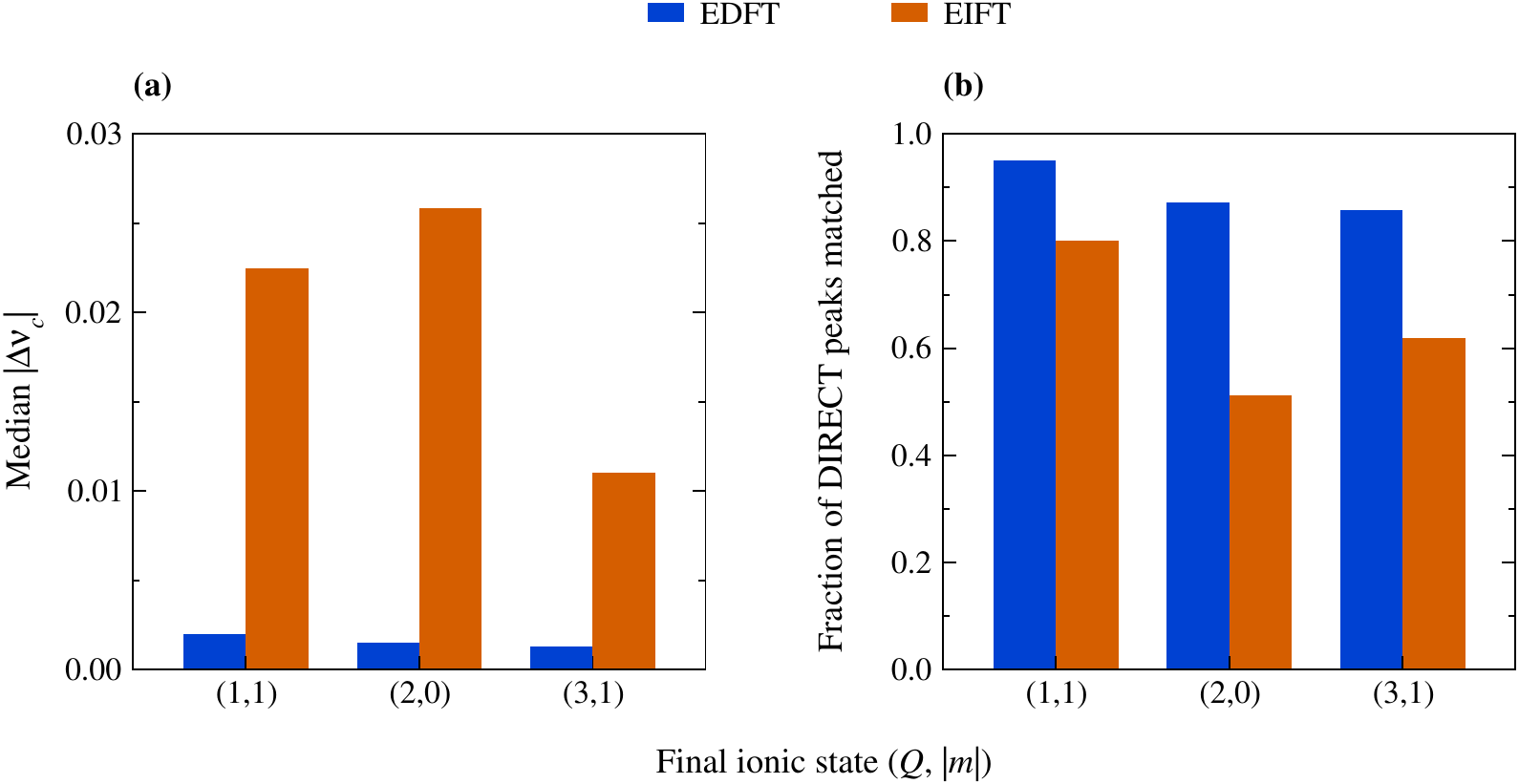}
\caption{Peak matching for the three excitation probabilities.
(a) Median absolute displacement $|\Delta\nu_c|$ from DIRECT
among the peaks paired with each method. (b) Fraction of DIRECT
peaks paired. Blue bars show EDFT and orange bars show EIFT at
$\mathcal E_{\mathrm{ref}}=0.010\,\Ha$. Both ordinates are dimensionless.}
\label{fig:resonance-metrics}
\end{figure*}

Figure~\ref{fig:cross-sections} displays both maxima and minima
of the cross section in selected energy intervals. For the
peak positions in Fig.~\ref{fig:resonance-metrics} we use the
excitation probability over the full open interval of each transition.
Peaks are identified as maxima in the logarithm of the ratio of
two Gaussian-smoothed probabilities, at resolutions of
$1\,\cmn$ and $100\,\cmn$. The latter defines the local
background. The maxima for each approximate method are paired
one-to-one with DIRECT peaks in energy order, using their
positions and integrated excess above the background
(Appendix~\ref{app:methods}). The displacement of each pair
is reported in effective quantum number as
\[
 |\Delta\nu_c|=|\nu_c(E_r^X)-\nu_c(E_r^{\rm dir})|,\quad
 \nu_c(E)=[2(E_c^+-E)]^{-1/2},
\]
with energies in hartree. We take $E_c^+$ to be the first ionic
threshold above the DIRECT peak. Both peaks in every pair used
for these comparisons lie between the same two ionic thresholds.
This defines a local
scale for comparing positions without assigning the peaks to
individual Rydberg series. Figure~\ref{fig:resonance-metrics}
gives the median $|\Delta\nu_c|$ and the
fraction of DIRECT peaks matched.

With symmetrized reaction matrices and
$\mathcal E_{\mathrm{ref}}=0.010\,\Ha$ for EIFT, the median
$|\Delta\nu_c|$ ranges from $0.0013$ to $0.0020$ for EDFT and from $0.011$ to
$0.026$ for EIFT. EDFT also matches a larger fraction of the
DIRECT peaks for each transition.

At $\mathcal E_{\mathrm{ref}}=0.010\,\Ha$, this ordering in median
displacements and matched fractions holds on the three finest grids.
For $(0,0)\to(1,1)$ on the finest grid, omitting symmetrization
increases the median EDFT $|\Delta\nu_c|$ from $0.0020$ to $0.0066$.

\begin{figure}[!tbp]
\centering
\includegraphics[width=\columnwidth]{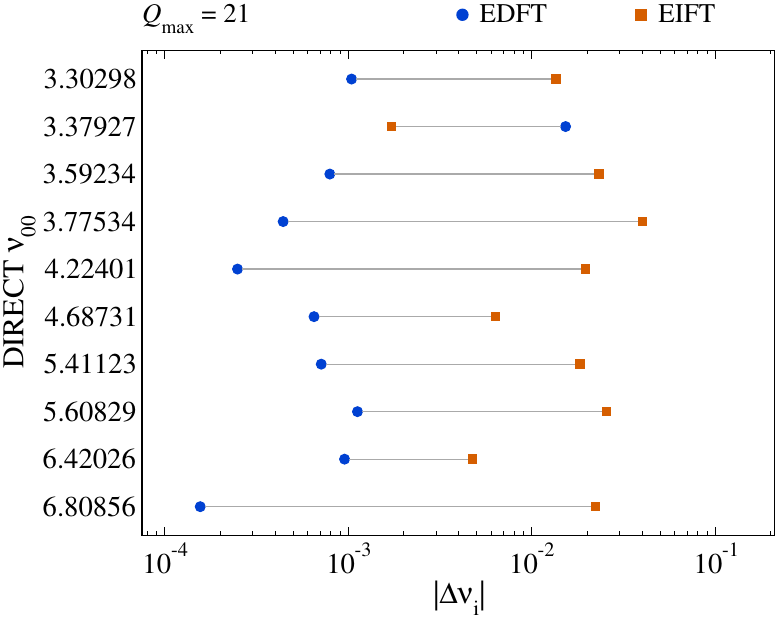}
\caption{Bound-level displacements with symmetrized reaction matrices
in the $J_2=+1$ block at $Q_{\max}=21$. Each row is labeled by the
DIRECT value of $\nu_{00}$ for one of the ten levels paired with
both methods. Blue circles (EDFT) and orange squares (EIFT at
$\mathcal E_{\mathrm{ref}}=0.010\,\Ha$) give the dimensionless
displacement $|\Delta\nu_i|$ on a logarithmic scale. For each row,
the threshold of the dominant DIRECT channel $i$ is used for both
displacements.}
\label{fig:bound}
\end{figure}

\subsection{Bound levels}
\label{sec:bound-result}
The comparison covers bound levels in $3\leq\nu_{00}\leq7$.
For each matched DIRECT level, the largest $|Z_i|$ identifies
the dominant channel $i$ (Appendix~\ref{app:bound-identification}).
Its ionic threshold $E_i^+$ defines
$\nu_i=[2(E_i^+-E)]^{-1/2}$ at the three level energies.
For $X=\mathrm{EDFT}$ or $\mathrm{EIFT}$, the displacement is
$|\Delta\nu_i|=|\nu_i^X-\nu_i^{\rm DIRECT}|$.

At $Q_{\max}=21$ and $\mathcal E_{\mathrm{ref}}=0.010\,\Ha$
for EIFT, EDFT gives the smaller displacement for nine of the
ten levels paired with both methods (Fig.~\ref{fig:bound}).

\begin{table}[t]
\caption{Sensitivity of the EIFT results to the reference energy.
Matched DIRECT peaks are summed over the three transitions. For
the same ten DIRECT levels at $Q_{\max}=21$ paired with both
methods at all three energies, the last column counts how often
EDFT and EIFT, respectively, give smaller $|\Delta\nu_i|$.
Both comparisons use symmetrized reaction matrices.}
\label{tab:epsref-sensitivity}
\begin{ruledtabular}
\setlength{\tabcolsep}{3pt}
\begin{tabular}{@{}lccc@{}}
Method & $\mathcal E_{\mathrm{ref}}/\Ha$
& \shortstack{DIRECT\\peaks matched}
& \shortstack{Closer levels\\(EDFT : EIFT)} \\
\hline
EDFT & ---   & $71/80$ & --- \\
EIFT & 0.000 & $49/80$ & $9:1$ \\
EIFT & 0.010 & $49/80$ & $9:1$ \\
EIFT & 0.020 & $51/80$ & $8:2$ \\
\end{tabular}
\end{ruledtabular}
\end{table}

\subsection{Choice of the EIFT reference energy}
\label{sec:epsref-results}
We repeated the EIFT calculation at fixed energies of $0$ and
$0.020\,\Ha$. At all three EIFT reference energies, EDFT gives
smaller median resonance displacements and matches a larger
fraction of DIRECT peaks for every transition. EDFT also gives
smaller $|\Delta\nu_i|$ for at least eight of the ten bound levels
common to all three comparisons. Table~\ref{tab:epsref-sensitivity}
gives the peak totals and the bound-level counts.

\section{Discussion and outlook}
\label{sec:discussion}

At a fixed total energy, channels attached to different ionic
thresholds leave different energies for the electron. The fixed-nuclei
phases vary appreciably over this range. The direct solution for the
same electron--bending Hamiltonian allows us to measure how much
of this dependence the vibrational frame transformation must retain.

The clearest evidence comes from the resonance positions. Of the
80 DIRECT peaks across the three transitions, 46 are matched by
both methods with symmetrized reaction matrices and
$\mathcal E_{\mathrm{ref}}=0.010\,\Ha$ for EIFT. For 43 of these
46 peaks, EDFT gives a smaller $|\Delta\nu_c|$ than EIFT.
At this reference energy, EDFT
gives the smaller median displacement for each transition with or
without symmetrization and matches a larger fraction of DIRECT
peaks with the symmetrized reaction matrices.

An energy integral can be less discriminating. With symmetrized
reaction matrices at $0.010\,\Ha$ for EIFT, the integrated-probability
errors range from $0.17\%$ to $0.56\%$ for EDFT and from $1.3\%$
to $3.0\%$ for EIFT. The energy integral can agree while errors
in different parts of
the spectrum compensate. For the integrated probability of $(3,1)$
at the primary reference energy, omitting symmetrization reverses
the ordering.

Below threshold, at $Q_{\max}=21$ and
$\mathcal E_{\mathrm{ref}}=0.010\,\Ha$ for EIFT, EDFT gives the
smaller $|\Delta\nu_i|$ for nine of the ten levels paired with
both methods (Fig.~\ref{fig:bound}).

The harmonic bending coordinate and the two coupled electronic
components isolate the effect of the energy argument in this test.
Retaining the channel-dependent electron energy improves the
predicted resonance positions for all three bending excitations.
The benchmark thus extends direct tests of EDFT from diatomic
systems~\cite{Hvizdos2025,Hvizdos2026} to a triatomic model with
Jahn--Teller coupling.

Extending the comparison to quantitative polyatomic scattering
would require projecting \emph{ab initio} fixed-nuclei scattering
matrices, resolved in electron energy and nuclear geometry, onto
ionic rovibrational eigenstates. The rotational and nuclear-spin
channels can be treated within the MQDT framework already developed
for $\mathrm{H}_3^+$ recombination and excitation
\cite{KokooulineGreene2003,Kokoouline2010}.

The \emph{gerade} and \emph{ungerade} studies of molecular hydrogen
show how to include dissociation channels in
EDFT~\cite{Hvizdos2025,Hvizdos2026}. Recent MQDT studies of diatomic
molecular ions have addressed a range of inelastic and reactive
electron collisions~\cite{Hassaine2025b,Djuissi2024,Hassaine2024,Hassaine2026}.
Including dissociation in the bending model would allow vibrational
excitation and dissociative recombination to be treated in the same
$e$--$\mathrm{H}_3^+$ calculation.

\begin{acknowledgments}
This work was supported in part by the Department of Energy, Office of
Science, Office of Basic Energy Sciences, Award No.~DE-SC0010545.
\end{acknowledgments}

\section*{Data availability}
There are no publicly available research data or software supporting this
manuscript. Requests for further information or data should be sent to the
authors.

\appendix
\section{Bending coordinates and fit of the electronic interaction}
\label{app:calibration}

Let $r_i$ be the length of the bond opposite proton $i$ and
$\Delta r_i=r_i-1.6504\,\abohr$. In the bending plane,
$\Delta r_1+\Delta r_2+\Delta r_3=0$. The dimensionless coordinates of
Sec.~\ref{sec:coordinates} are~\cite{KokooulineGreene2003,Kokoouline2010}
\begin{align}
 Q_x&=\frac{\mathcal F}{\sqrt{3}}
      (2\Delta r_3-\Delta r_2-\Delta r_1)=\rho\cos\phi,\nonumber\\
 Q_y&=\mathcal F(\Delta r_2-\Delta r_1)=\rho\sin\phi,
 \qquad \mathcal F=2.639255\,\abohr^{-1}.
\end{align}

We use the electronic phase parameters obtained from the
fixed-nuclei electron--$\mathrm{H}_3^+$ scattering calculations
reported in Ref.~\cite{Znotins2025} to set the interaction
coefficients. These parameters are $\mu_0=0.37$,
$\delta=-4100\,\cmn$ and $\lambda_{\rm JT}=-32000\,\cmn$.
The equilateral quantum defect at the calibration energy is fixed to $\mu_0$.
Removing the equilateral phase $\pi\mu_0$ gives the reference
reaction-matrix eigenvalues used in the fit,
\begin{equation}
 \kappa_\pm^{\rm ref}(\rho)=\mathcal D\rho^2\pm\mathcal L\rho.
 \label{eq:reference-kappa}
\end{equation}
Here $\mathcal D=-\pi\delta/(\Ha/hc)=0.0586880$ and
$\mathcal L=-\pi\lambda_{\rm JT}/(\Ha/hc)=0.458053$, with
$\Ha/hc=219474.63137\,\cmn$. The coefficient $\lambda_0$ in
Eq.~\eqref{eq:bending-interaction} is fitted to these electronic
data. The ionic bending energies remain those of the oscillator.

For a residual reaction-matrix
eigenvalue $\kappa_\pm$, the corresponding energy relative to the
fixed-nuclei ionization threshold is~\cite{StaibDomcke1990}
\begin{align}
 \nu_{N\pm}&=N-\mu_0-\pi^{-1}\arctan\kappa_\pm,\nonumber\\
 \mathcal E_{N\pm}&=-1/(2\nu_{N\pm}^2).
 \label{eq:Rydberg-branches}
\end{align}

The coefficients in Eq.~\eqref{eq:interaction-fit} come from a
fixed-nuclei calculation with the undamped interaction at
$\mathcal E_{\rm cal}=10^{-5}\,\Ha$. The calculation used the surface
values $F$ of the two independent radial solutions and their
derivatives $F'$ to obtain $R=F(F')^{-1}$. In the present benchmark,
both the fixed-nuclei and coupled calculations use the variational
$R$ matrix [Eqs.~\eqref{eq:surface-R} and~\eqref{eq:spectral-R}].
In an earlier comparison of the two extractions, we matched both
to the same exterior reference functions. The largest differences
in short-range eigenphases were $1.83\times10^{-9}\,\mathrm{rad}$
over 49 fixed-nuclei cases and $1.13\times10^{-9}\,\mathrm{rad}$
at eight total energies in the 18-channel $J_2=+1$ DIRECT block of
the earlier stretch--bend model, with the symmetric stretch in its
ground state and the bending basis truncated at $Q_{\max}=17$.
At $\rho=0$ we determined $\beta_0$ by solving
\begin{equation}
 \tfrac12\operatorname{Re}\Tr K^{\rm raw}(0;\mathcal E_{\rm cal})
 =\tan(\pi\mu_0),
\end{equation}
where $K^{\rm raw}$ is evaluated with the original Coulomb reference
functions. We chose the root nearest the starting value $-1.145$.
We then rotated the reference functions through $\pi\mu_0$ and held
$\beta_0$ fixed. At $\phi=\pi/2$ and
$\rho=0.006,0.010,0.012,0.015$, we fitted the diagonal element of the
residual reaction matrix to $\mathcal D\rho^2$ and the real part of
$e^{-i\phi}K^{\rm res}_{12}$ to $\mathcal L\rho$
[Eq.~\eqref{eq:reference-kappa}]. This gave starting values for
$\beta_2$ and $\lambda_0$.

For each trial interval $0\le\rho\le\rho_{\max}$ we fitted both
branches of the $N=3$ and $N=4$ curves in Eq.~\eqref{eq:Rydberg-branches}.
Each energy difference $\mathcal E_{N\pm}^{\rm model}-\mathcal E_{N\pm}^{\rm ref}$
had the same weight in the least-squares fit. The fit also penalized
ill-conditioned matching, large residual reaction matrices, and a
nonzero imaginary part of $e^{-i\phi}K^{\rm res}_{12}$. We required
the RMS and maximum absolute energy differences to be at most
$100$ and $300\,\cmn$, respectively. At every fitted geometry we also
required
\begin{equation}
 \cond(B_{\rm rot})\le10^5,\qquad
 \cond(\operatorname{Re}\Gamma)\le10^8,
\end{equation}
where $\cond$ denotes the two-norm condition number.
Here $B_{\rm rot}=g_{\rm rot}-g'_{\rm rot}R$ is the denominator in
the Coulomb matching with the rotated references at $r_m$.
The two-component electronic Hamiltonian and overlap give
$\Gamma=-2(\mathcal H-\mathcal E_{\rm cal}O)$ using the fixed-nuclei
matrices of Sec.~\ref{sec:fixed-nuclei-interaction}. The second condition uses its elementwise real part at
$\phi=\pi/2$.

\begin{table*}[t]
\caption{Convergence of the bending calculation. The continuum
columns give the largest percentage change among the three transitions
and the methods affected by each test. The phase-table tests apply
to EDFT and EIFT. The lower part compares bound levels within each
method using its original $C,S$ pair. The denominator in each count is the larger number of
levels found in the two calculations.}
\label{tab:convergence}
\begin{ruledtabular}
\begin{tabular}{llrr}
Parameter & Settings compared & Window integral of $P$ (\%) & Pointwise change (\%) \\
\hline
Phase-table range $\rho_{\rm tab}$ & $6\to9$ at $Q_{\max}=17$ & 0.0665 & 0.0997 \\
Bending cutoff $Q_{\max}$ & $17\to19$ & 0.213 & 0.785 \\
 & $19\to21$ & 0.260 & 0.914 \\
Electronic knot intervals & $69\to85$ & $7.03\times10^{-7}$ & $1.54\times10^{-6}$ \\
Matching radius $r_m/\abohr$ & $6\to7$ & $1.08\times10^{-4}$ & $4.77\times10^{-5}$ \\
Bending box and phase table & $\rho_{\rm box}=\rho_{\rm tab}:\ 9\to10$ & 0.00289 & 0.00342 \\
Bending quadrature points & $240\to320$ & 0.00504 & 0.00459 \\
Phase-table geometries & $121\to241$ & 0.0448 & 0.0670 \\
Phase-table electronic energies & $48\to95$ & 0.0111 & 0.00520 \\
\hline
Collision energies & Points per $\nu_c$ interval &
  Full integral of $P$ (\%) & Full integral of $\sigma$ (\%) \\
\hline
$2440\to4866$ & $385\to769$ & 0.220 & 0.192 \\
$4866\to9720$ & $769\to1537$ & 0.254 & 0.222 \\
$9720\to19\,439$ & $1537\to3073$ & 0.0741 & 0.0669 \\
\hline
Bound-level test & Method & Matched levels & Maximum $|\Delta\nu_{00}|$ \\
\hline
Scan points $1201\to2401$, $Q_{\max}=21$ & DIRECT & 13 of 13 & $1.79\times10^{-10}$ \\
 & EDFT & 13 of 13 & $1.38\times10^{-10}$ \\
 & EIFT & 15 of 15 & $9.12\times10^{-11}$ \\
Bending cutoff $Q_{\max}:\ 21\to23$ & DIRECT & 12 of 13 & 0.0485 \\
 & EDFT & 12 of 13 & 0.0545 \\
 & EIFT & 13 of 15 & 0.126 \\
Bending cutoff $Q_{\max}:\ 23\to25$ & DIRECT & 12 of 13 & 0.0454 \\
 & EDFT & 12 of 13 & 0.0609 \\
 & EIFT & 14 of 16 & 0.106 \\
\end{tabular}
\end{ruledtabular}
\end{table*}

We chose the largest tested interval satisfying these conditions
with a quadratic diagonal interaction ($\beta_4=0$). The grid for
$\rho_{\max}=2.1$ comprised $\rho=0,0.003,0.006,0.010,0.015$ and 37
equally spaced points from $0.05$ to $2.1$. The RMS and maximum
residuals were $61.07$ and $257.05\,\cmn$. Evaluating the same
coefficients at 211 points spaced by $0.01$ over the same interval
gave $62.63$ and $257.05\,\cmn$. Refitting on the next wider interval,
through $\rho=2.2$, gave a maximum residual of $310.56\,\cmn$.
An additional diagonal term $\beta_4\rho^4$ extended the accepted
interval to $2.5$. We used the quadratic fit to keep the electronic
interaction specified by the three coefficients in
Eq.~\eqref{eq:interaction-fit}.

To test the effect of the fit interval on excitation, we repeated
all three scattering calculations on the same $19\,439$ energies
using the fit through $\rho=2.0$ ($\beta_2=-0.13837360$,
$\lambda_0=-0.53998841$, with $\beta_0$ unchanged).
Relative to the fit through $\rho=2.1$, the DIRECT probabilities
integrated from each excitation threshold to $10\,000\,\cmn$
increase by 0.24\%, 0.65\%, and 4.97\% for $(1,1)$, $(2,0)$, and
$(3,1)$, respectively. With either fit, EDFT gives smaller errors
than EIFT at $\mathcal E_{\mathrm{ref}}=0.010\,\Ha$ in integrated
probability for each transition. The median $|\Delta\nu_c|$
is also smaller for EDFT with either fit.

\section{Numerical convergence}
\label{app:convergence}

Table~\ref{tab:convergence} gives the changes within each method
when we increase the basis size, extend the integration domain,
or refine a numerical grid. For the parameter tests we use the
same collision energies for both settings. We select 129 energies in
each interval of Fig.~\ref{fig:cross-sections} and 27 energies across
the full range. Within each interval we integrate the probability
$P$ by the trapezoidal rule using all selected energies there. For each transition and
method, the pointwise measure is $\max|P_2-P_1|/\max P_2$, with
both maxima taken over these 27 energies. Subscripts 1 and 2
refer to the first and second settings listed. For integrals, the
denominator is the integral obtained with the second setting.

For the nested collision-energy grids we integrate from each
excitation threshold to $10\,000\,\cmn$. Between the last two
grids we compared the detected peaks within each of the three
intervals in Fig.~\ref{fig:cross-sections}. All peaks found
with EDFT and EIFT could be matched across grids.
For DIRECT, we matched all eight $(1,1)$ peaks, all seven
$(2,0)$ peaks, and five of the six $(3,1)$ peaks.
In the DIRECT $(3,1)$ interval the peak detector
selected the maximum at $9299.00\,\cmn$ on the 9720-point grid
and the one at $9340.85\,\cmn$ on the 19\,439-point grid.
Two local refinements, adding 517 and then 1036 DIRECT energies
between $9280$ and $9403\,\cmn$, both retained the peak at
$9340.85\,\cmn$ to within the $0.05\,\cmn$ resolution
of the peak search.

For the original $C,S$ pairs, doubling the number of scan
intervals at $Q_{\max}=21$ recovered every detected bound level.
Table~\ref{tab:convergence} also gives the changes with this
prescription when the bending basis is enlarged.
For the comparison from $Q_{\max}=23$ to 25 we extended the
electronic phase table by one point to $-0.34851\,\Ha$, keeping
all original points. At $Q_{\max}=23$, this reproduced every
previously detected level to within $1.6\times10^{-14}$ in
$\nu_{00}$. For the symmetrized calculation at $Q_{\max}=21$ and
$\mathcal E_{\mathrm{ref}}=0.010\,\Ha$, the 2401- and 4801-point
scans give the same root counts for each method and agree to
within $2\times10^{-10}$ in $\nu_{00}$.

\section{Comparison of excitation probabilities and bound levels}
\label{app:methods}

\subsection{Integrated excitation probabilities}
The energy integral for each final state extends from its threshold
$E_f^+$ to $10000\,\cmn$. We integrate the piecewise-linear probability
in collision energy, including in the windows sampled uniformly in
effective quantum number.

\subsection{Positions of resolved resonances}
We divide the integration interval into equal bins of width at
most $0.05\,\cmn$. The integral of the linear curve in each bin,
divided by its width, gives the mean probability there. We convolve
this curve with a Gaussian of full width at half maximum $w$, setting
the probability to zero outside the interval. Let $P_{X,w}$ denote
the smoothed probability.
For each method we detect peaks of the logarithmic contrast
\begin{equation}
 L_X(E)=\log_{10}\frac{P_{X,1}(E)+\delta_X}
                           {P_{X,100}(E)+\delta_X},
 \label{eq:app-peak-contrast}
\end{equation}
where $1$ and $100$ specify the Gaussian widths in $\cmn$. The
offset $\delta_X$ is $10^{-12}$ times the 99th percentile of the
positive values of $P_{X,1}$. A peak must lie at least $2\,\cmn$
above threshold and be separated from the next detected peak by at
least $2\,\cmn$. Its prominence must be at least 0.30 decades.
On each side of the peak we find the minimum of $L_X$ before a
higher peak or the interval boundary is reached. The prominence is
the height above the higher of these two minima. Between their
energies we integrate the positive part of $P_{X,1}-P_{X,100}$ to
obtain the peak strength $s$.

We pair peaks one-to-one in energy order. A DIRECT peak $i$ and a
peak $j$ from method $X$ can be paired if their separation
$|\Delta E_{ij}|$ is at most $\tau_E=20\,\cmn$. The cost of this pair is
\begin{equation}
 \left(\frac{\Delta E_{ij}}{\tau_E}\right)^2
 +\frac14\left[\ln\left(\frac{s_j^X}{s_i^{\rm dir}}\right)\right]^2 .
 \label{eq:app-peak-cost}
\end{equation}
Leaving any peak unpaired costs one. Dynamic programming minimizes
the sum of these costs. We retain these pairs when converting their
positions to $\nu_c$ and take the median of the individual
$|\Delta\nu_c|$ values. With $\mathcal E_{\mathrm{ref}}=0.010\,\Ha$
for EIFT, both $\tau_E=15\,\cmn$ and $25\,\cmn$ give smaller
median $|\Delta\nu_c|$ values for EDFT on all three transitions.
For the comparison between grids
in Appendix~\ref{app:convergence}, both peak energies in each
window use the ionic threshold specified in Fig.~\ref{fig:cross-sections}.

\subsection{Bound-level identification}
\label{app:bound-identification}
The bound-level search spans $3\leq\nu_{00}\leq7$. The main
calculation uses $(I,K)$ in Eq.~\eqref{eq:bound-secular}.
The comparison without symmetrization uses the original $(C,S)$ pair. 

To evaluate the secular condition, we orthonormalize the columns of the stacked
pair by a QR decomposition with positive diagonal in the
triangular factor. Let $C_q$ and $S_q$ be the upper and lower halves
of its orthonormal factor. The matrix element in row $a$ and
column $b$ is $\sin(\pi\nu_a)(C_q)_{ab}+\cos(\pi\nu_a)(S_q)_{ab}$.
We divide row $a$ by
$[\sum_b(|(C_q)_{ab}|^2+|(S_q)_{ab}|^2)]^{1/2}$. Both operations
preserve the zeros of the determinant. 

We refine intervals with a
determinant sign change and local minima of the singular-value
ratio $s_{\min}/\max(1,s_{\max})$. We accept a root when this
ratio is at most $10^{-6}$. Candidates within $10^{-8}$ in
$\nu_{00}$ are counted once.

For a root with one resolved null vector $v$, the ionic channel
with the largest
$|(C_qv)_a|^2+|(S_qv)_a|^2$ supplies its vibrational label.
We normalize these weights to sum to one. They describe the
coefficients of the exterior reference functions. We pair roots
with resolved labels and $|\Delta\nu_{00}|\le0.15$. If the
labels differ and both largest weights reach 0.60, that pair is
excluded. We maximize the number of pairs, and among assignments
of that size minimize the sum of $|\Delta\nu_{00}|$ with a penalty
of 0.025 for each differing label.

For the displacements in Fig.~\ref{fig:bound}, we use the MQDT
coefficients in Eq.~(A8) of Ref.~\cite{PielGreene2026} that determine the channel decomposition of a bound state, which gives the dominant channel and its corresponding ionization
threshold for each paired DIRECT level. Let $\bm a$ be the
null vector of Eq.~\eqref{eq:bound-secular} in the $(I,K)$
representation at that level. The coefficients are
\[
 Z_j \propto \nu_j^{3/2}\frac{a_j}{\cos\beta_j},
 \qquad \beta_j=\pi(\nu_j-\ell),\qquad \ell=1.
\]
We evaluate the ratio at a root as
$\cos\beta_j\,a_j-\sin\beta_j(K\bm a)_j$.
The normalization factor is common to all channels of a level.
The channel $i$ with the largest $|Z_j|$ sets the common threshold
for the displacement in $|\Delta\nu_i|$.  This is a useful measure of the error because ultimately the error in the effective quantum number is a measure of the phase error in the wavefunction, as we know from quantum defect theory.

At $Q_{\max}=21$ and $\mathcal E_{\mathrm{ref}}=0.010\,\Ha$,
using the original $C,S$ pair gives smaller EDFT displacements
in $|\Delta\nu_i|$ for the same nine of the ten levels as in
Fig.~\ref{fig:bound}. All 13 DIRECT roots change by less than
$2\times10^{-10}$ in $\nu_{00}$ between the two prescriptions.

To identify the same DIRECT level in successive bases, we extend
the normalized exterior coefficient vector $(C_qv,S_qv)$ of the
smaller basis by zeros. We check that each partner gives the
largest absolute overlap of the other and that the pair is
selected by the assignment maximizing the total absolute overlap.

The DIRECT level at $\nu_{00}=3.38$ shifts to $3.47$ as
$Q_{\max}$ increases from 21 to 25.

\bibliography{references}
\end{document}